\documentclass[twocolumn]{aastex631}
\usepackage{graphicx} 
\usepackage{amsmath}
\usepackage{xspace}
\IfFileExists{CJKutf8.sty}{\usepackage{CJKutf8}}{\newenvironment{CJK*}[2]{\ignorespaces}{\ignorespacesafterend}}

\defcitealias{Schmidt2020}{Schmidt \& Malz, et al.}
\newcommand{\citepDC}{(\citetalias{Schmidt2020} \citeyear{Schmidt2020})\xspace}
\newcommand{\citetDC}{\citetalias{Schmidt2020} (\citeyear{Schmidt2020})\xspace}
\newcommand{\citeaDC}{\citetalias{Schmidt2020} \citeyear{Schmidt2020}\xspace}

\begin{document}

\title{Combining Heterogeneous Photometric Redshift Estimators: \\
A Test of Post-hoc Ensemble Strategies on Rubin Observatory Data Preview 1}

\author[0009-0003-9682-1531]{Ruixing Liang}
\affiliation{Department of Astronomy, University of Illinois Urbana-Champaign, 1002 W. Green St., Urbana, IL 61801, USA}
\affiliation{NSF-Simons AI Institute for the Sky (SkAI), 172 E. Chestnut St., Chicago, IL 60611, USA}
\correspondingauthor{Ruixing Liang}
\email{rl39@illinois.edu}

\author{Aadya Agrawal}
\affiliation{Department of Astronomy, University of Illinois Urbana-Champaign, 1002 W. Green St., Urbana, IL 61801, USA}
\affiliation{NSF-Simons AI Institute for the Sky (SkAI), 172 E. Chestnut St., Chicago, IL 60611, USA}

\author[0000-0001-6022-0484]{Gautham Narayan}
\affiliation{Department of Astronomy, University of Illinois Urbana-Champaign, 1002 W. Green St., Urbana, IL 61801, USA}
\affiliation{NSF-Simons AI Institute for the Sky (SkAI), 172 E. Chestnut St., Chicago, IL 60611, USA}
\affiliation{Center for AstroPhysical Surveys (CAPS), NCSA, 1205 W. Clark St., Urbana, IL 61801, USA}

\author[0000-0002-8676-1622]{Alex I. Malz}
\affiliation{Space Telescope Science Institute, 3700 San Martin Dr, Baltimore, MD 21218, USA}

\author[0000-0002-2495-3514]{John~Franklin~Crenshaw}
\affiliation{Kavli Institute for Particle Astrophysics and Cosmology, USA}
\affiliation{Department of Physics, Stanford University, Stanford, CA 94305-4085, USA}
\affiliation{SLAC National Accelerator Laboratory, 2575 Sand Hill Road, Menlo Park, CA 94025, USA}

\author[0000-0003-2573-9832]{Joshua S.~Speagle\IfFileExists{CJKutf8.sty}{ (\protect\begin{CJK*}{UTF8}{gbsn}沈佳士\protect\end{CJK*})}{}}
\affiliation{David A. Dunlap Department of Astronomy \& Astrophysics, University of Toronto, Toronto, ON M5S 3H4, Canada}
\affiliation{Department of Statistical Sciences, University of Toronto, Toronto, ON M5G 1Z5, Canada}
\affiliation{Department of Computer Science, University of Toronto, 40 St George Street, Toronto, ON M5S 2E4, Canada}
\affiliation{Dunlap Institute for Astronomy \& Astrophysics, University of Toronto, Toronto, ON M5S 3H4, Canada}
\affiliation{Data Sciences Institute, University of Toronto, Toronto, ON M5G 1Z5, Canada}

\author[0000-0002-5665-7912]{Biprateep Dey}
\affiliation{Canadian Institute for Theoretical Astrophysics (CITA), University of Toronto, Toronto, ON M5S 3H8, Canada}
\affiliation{Dunlap Institute for Astronomy \& Astrophysics, University of Toronto, Toronto, ON M5S 3H4, Canada}
\affiliation{Vector Institute, Toronto, ON M5G 0C6, Canada}

\begin{abstract}
For applications of photometric redshift (photo-$z$) estimates involving sample selection, it is desirable to reconcile or otherwise choose from multiple estimates that may disagree with one another.
However, template-fitting, empirical, and image-based photo-$z$ estimators tend to underperform in different regions of color--magnitude--redshift space, suggesting a route toward combining outputs for this purpose. 
We combine five unmodified estimators on Rubin Observatory Data Preview 1 (DP1) sources in the Extended Chandra Deep Field-South (ECDF-S). 
The combined estimates are meant for per-object decisions, such as selecting targets for spectroscopic follow-up, not for population-level inference. 
We test reliability weighting, which averages the estimates with weights that decrease with a second-stage prediction of each estimator's per-object error, and direct regression of the redshift, including with the tabular foundation model TabPFN. 
On 1042 held-out galaxies with reference redshifts $z\le0.8$, reliability weighting and TabPFN reduce scatter by 17\% and 21\% and outlier rate by 40\% and 45\% relative to the best single estimator, and do not differ significantly. 
The median, a fixed-rule baseline, recovers most of the reduction in outlier rate but only a third of that in scatter. 
TabPFN reaches the same accuracy from photometry alone; adding the base estimates halves its bias at $z<0.5$. 
Both give redshift distributions with a 16--17\% lower continuous ranked probability score; those of TabPFN are calibrated. 
Applied without refitting to Data Preview 2 in ECDF-S and COSMOS, both keep a significant reduction in outlier rate, and the weights down-weight an estimator that fails in COSMOS.
\end{abstract}

\section{Introduction}
\label{sec:intro}

Accurate redshift estimation is central to extracting cosmological and astrophysical information from wide-field imaging surveys. 
Redshifts provide the link between observed photometry and distance, enabling the reconstruction of large-scale structure \citep{Abbott2022DESY3, newman2022} and the interpretation of galaxy and extragalactic transient populations. 
Many key analyses, including weak-lensing tomography \citep{Hildebrandt2012CFHTLenS, Myles2021}, transient luminosity inference \citep{Mitra2023, Chen2025}, and strong-lensing modeling \citep{Treu2016, Treu2022}, depend explicitly on the relative redshifts of sources and lenses.  
Consequently, both the precision and reliability of redshift estimates directly affect the scientific return of modern survey programs.

Although spectroscopic redshifts (spec-$z$) provide the highest precision, they are too resource-intensive to obtain for the roughly 20 billion galaxies the Vera C. Rubin Observatory will detect \citep{Ivezic2019, newman2022}.
Spectroscopy of faint sources requires long exposures on powerful and thus scarce instruments, and even with highly multiplexed instruments, spectroscopic samples remain orders of magnitude smaller than the photometric samples from which they are drawn. 
The target selection criteria that make spectroscopic measurement feasible also make the resulting sample nonrepresentative and incomplete: 
spectroscopically confirmed galaxies are weighted toward bright, high-surface-brightness, strong-emission-line galaxies, and they do not span the color and magnitude space of the photometric sample \citep{newman2022}. 

The same capacity limit applies in the time domain; the Rubin Observatory Legacy Survey of Space and Time (LSST) is forecasted to produce on the order of ten million transient alerts per night and to detect millions of supernovae over the ten-year survey \citep{Ivezic2019, LSSTScienceBook2009}, far exceeding available spectroscopic resources, so host-galaxy photometric redshifts (photo-$z$) are a key input to both photometric classification and candidate prioritization.
Photometric redshifts are therefore the only practical route to redshift estimates for the LSST galaxy and extragalactic transient samples.

The key challenge is that photo-$z$ estimation remains limited by both physical degeneracies and model-dependent failure modes, in addition to noisy, low-information-density data. 
For example, the 4000\,\AA\ break of a galaxy at low redshift and the Lyman break of a galaxy at $z \sim 3$ can produce similar colors \citep{Ilbert2006LePhare2, Wittman2009}.
Broadband photometry compresses high-dimensional spectral information into a small number of colors, so different combinations of redshift and spectral energy distribution (SED) can produce similar observed fluxes \citep{newman2022, Salvato2019}. 
Meanwhile, many estimation models exist \citepDC, yet no one technique has emerged as obviously superior for all galaxies for which redshifts are desired. 

Template-based methods are limited by the realism and completeness of their template libraries and by filter coverage \citep{Speagle2016}, whereas machine-learning methods depend strongly on the representativity of their spectroscopic training sets and can degrade under domain shift \citep{Moskowitz2024}. 
Image-based methods, which can leverage morphology and blending structure unavailable to catalog-level estimators, are in turn sensitive to resolution and to mismatch between their training set imaging and the target survey \citep{Pasquet2019}. 
Additional complications, including blending, morphology-dependent effects, and poorly calibrated redshift probability density functions (PDFs), further limit performance (\citealt{newman2022}; \citeaDC). 

Combining estimators reduces the error to the extent that their errors differ. 
For a weighted average of point estimates, the squared error of the combination equals the weighted mean squared error of the members minus the weighted spread of the members about the combination \citep{KroghVedelsby1995}. 
The combination is therefore never worse than the weighted mean of its members, and it gains most when they disagree and nothing when their errors are identical. 
Fitting the combination on data not used to fit the members is known as stacking \citep{Wolpert1992, Breiman1996stacking}, and the combination of probabilistic forecasts has an extensive literature in statistics and forecasting \citep{GenestZidek1986, Hora2004, RanjanGneiting2010, GewekeAmisano2011, GneitingRanjan2013, Lichtendahl2013, Yao2018}. 
The gain also depends on the strength of the members. 
For machine-learning photo-$z$ estimates of Sloan Digital Sky Survey (SDSS) galaxies, \citet{Zitlau2016} found that stacking improved weak base learners by 2--21\% and a strong one by less than 3\%.

Combinations of photo-$z$ codes have improved on the individual codes. 
\citet{Dahlen2013} found that combining the estimates of several codes on Cosmic Assembly Near-infrared Deep Extragalactic Legacy Survey (CANDELS) photometry reduced both the scatter and the outlier fraction, and \citet{Kodra2023} combined the estimates and PDFs of six CANDELS groups into a single catalog. 
\citet{carrascokind2014} combined the PDFs of a supervised, an unsupervised and a template-fitting code on SDSS and DEEP2 Galaxy Redshift Survey data, with weights set by the shape of each PDF or fit within the cells of a self-organizing map, and by Bayesian model averaging and combination. 
\citet{Duncan2018b} and \citet{Hatfield2022} combined Gaussian-process and template-fitting estimates for each object with a hierarchical Bayesian model, the latter with \textsc{GPz} and \textsc{LePhare}, two of the estimators used here, on deep optical and near-infrared photometry. 
\citet{Cavuoti2017} instead used spectral types from template fitting to specialize machine-learning estimates on Kilo-Degree Survey data. 
Any such combination, and any second-stage model trained on the outputs of several codes, mixes the implicit priors imprinted on each estimate by its model and training set; 
these priors must be characterized before photo-$z$ PDFs can be used for downstream inference \citep{malz_how_2022, malz_how_2021}.

Even though combining photo-$z$ estimates makes the results unsuitable for downstream inference, a combined estimate may be appropriate for applications that use a per-object redshift to make a decision, such as allocating spectroscopic follow-up resources to extragalactic transients. 
The host-galaxy redshift may be a strong indicator of the true class of an ongoing transient, so an aggregate estimate and its uncertainty with respect to the input estimates could help identify good or bad candidates for follow-up; once the spectrum has been obtained, the photo-$z$ estimates are no longer used, e.g., to characterize the transient population. 
The choice of photo-$z$ estimator, combined or not, still affects the selection function of the followed-up sample, which is not traditionally characterized. We focus on the low-redshift regime, $z < 0.5$, more commonly associated with selection for spectroscopic follow-up, where degeneracies remain important even when an estimator performs well in global summary metrics.

In this work, we combine the outputs of five photo-$z$ estimators, one template-fitting, two empirical and two image-based, without modifying the estimators, to mitigate the degeneracies that no single estimator can entirely avoid. 
We use sources from the Vera C. Rubin Observatory Data Preview 1 (DP1; \citealt{RubinDP1}) in the Extended Chandra Deep Field-South (ECDF-S; \citealt{lehmer2005ecdfs}).

Our main combination, reliability weighting, differs from the cell-based weights of \citet{carrascokind2014}: 
a second-stage regressor predicts the error of each estimate for each object from the photometry, the disagreement between the estimators and summaries of their PDFs, so that the weights vary continuously with these features. 
We compare it with fixed combination rules, such as the median, and with second-stage models that predict the redshift directly. 
Among the latter is TabPFN \citep{Hollmann2025TabPFN, Jaeger2026TabPFN35}, a tabular foundation model: a transformer pretrained on synthetic datasets that predicts the target of new rows from a set of labeled rows supplied at prediction time, without task-specific training. 
\citet{Dey2026TFMphotoz} found that such models estimate photo-$z$ from simulated Rubin photometry more accurately than estimators designed for the task, and we use TabPFN as a benchmark. 

We then apply the fitted models without refitting to Rubin Data Preview 2 (DP2; \citealt{RubinDP2}) for the same ECDF-S galaxies and for the Cosmic Evolution Survey (COSMOS; \citealt{Scoville2007COSMOS}) field. 
To our knowledge, this is the first object-level combination of photo-$z$ estimators on Rubin data.
Section~\ref{sec:methods} describes the data, the base estimators and the combination strategies, Section~\ref{sec:results} presents the results on DP1 and DP2, Section~\ref{sec:discussion} discusses why the strategies behave differently and the limitations of this work, and Section~\ref{sec:conclusion} concludes.

\section{Methods}
\label{sec:methods}
Our method has two stages. 
In the first stage, five existing base photo-$z$ estimators (Section~\ref{subsec:base}) each produce a redshift PDF and a point estimate for every object. 
In the second stage, a model takes the base estimates, summaries of the base PDFs and the photometry of each object as inputs and produces a combined redshift (Section~\ref{subsec:ens-methods}). 
In reliability weighting, the main scheme, a regressor predicts the error of each base estimate for that object, and the estimates are averaged with weights that decrease with the predicted error; we compare it with fixed combination rules and with models that predict the redshift directly. 
The two stages are trained on disjoint subsets of the spectroscopic sample, and a third subset is reserved for evaluation (Section~\ref{sec:data}). 
Section~\ref{sec:metrics} defines the evaluation metrics.

\begin{figure*}[!t]
\includegraphics[width=\textwidth]{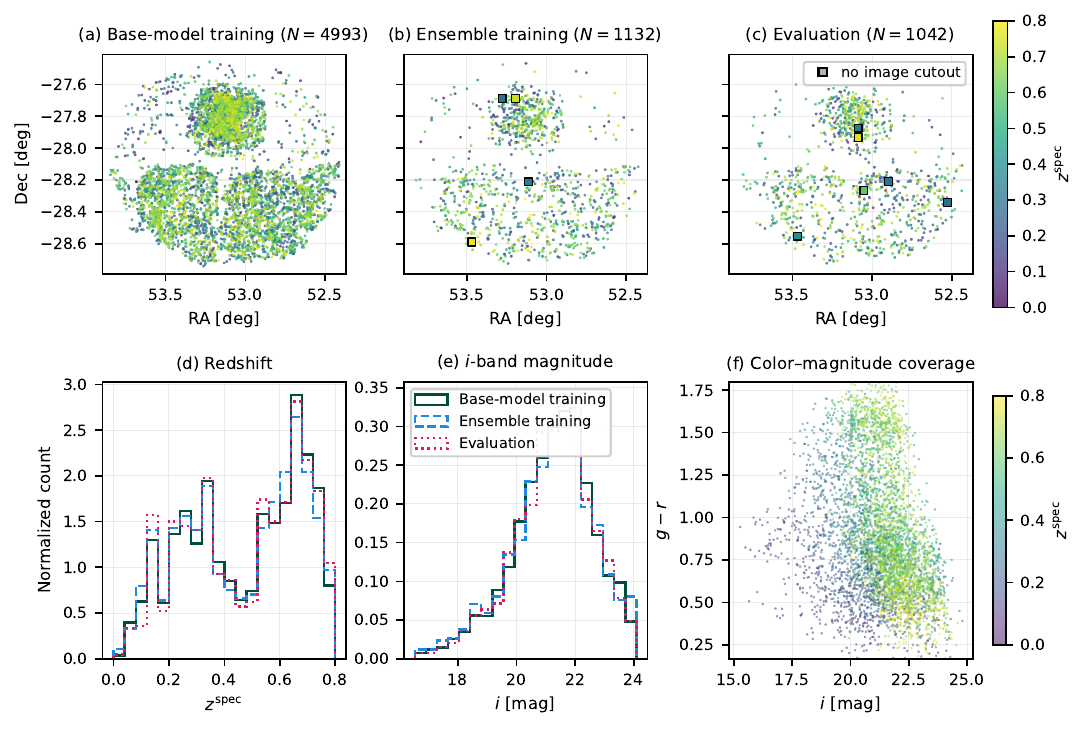}
\caption{Sky positions, redshift and magnitude distributions of the three subsets of the reference sample. 
\textbf{(a)--(c)}: Sky positions of the base-model training, ensemble-training and evaluation subsets, colored by $z^{\rm spec}$; $N$ in each panel title counts the objects in the common sample. 
Square markers denote the four ensemble-training and six evaluation objects without an image cutout, which are excluded from the common sample. 
\textbf{(d)--(e)}: Normalized distributions of $z^{\rm spec}$ and $i$-band magnitude for the base-model training (dark green, solid), ensemble-training (blue, dashed) and evaluation (magenta, dotted) subsets. \textbf{(f)}: $g - r$ against $i$ for the base-model training subset, colored by $z^{\rm spec}$. 
The bin-stratified split preserves the redshift and magnitude distributions across the three subsets. 
\label{fig:sample}}
\end{figure*}

\subsection{Data} 
\label{sec:data}

Our analysis uses the six-band ($ugrizy$) photometry of DP1 \citep{RubinDP1} sources in the ECDF-S field. The image-based estimator \textsc{Mantis Shrimp} (Section~\ref{subsubsec:shrimp}) instead uses imaging from the Galaxy Evolution Explorer (GALEX; \citealt{Martin2005GALEX}), the Panoramic Survey Telescope and Rapid Response System (Pan-STARRS; \citealt{Chambers2016PS1}) and unWISE \citep{Lang2014unWISE}.
Reference redshifts come from the compilation of \citet{Zhang2025DP1}, matched to DP1 objects within 0.75\arcsec. 
We exclude the multi-band photo-$z$ entries of the compilation, and require (cModel) magnitude $g < 25$, yielding a sample of 10157 reference objects. 
The regime of interest in this work is $z^{\rm spec} < 0.5$, but we train and evaluate on the 7177 (71\%) with $z^{\rm spec} \le 0.8$ so that the reference redshift $z^{\rm spec} = 0.5$ does not lie at the edge of the training range, to discourage empirical estimators from avoiding the discontinuity by pulling their predictions toward the interior of the range and truncating their PDFs; 
the interval $0.5 < z^{\rm spec} \le 0.8$ thus serves as a buffer, and we report all metrics both for $z^{\rm spec} \le 0.8$ and for $z^{\rm spec} < 0.5$. Because the cut is applied to the reference redshift, the metrics are conditional on the object lying at $z^{\rm spec} \le 0.8$; a photometrically selected sample would also contain objects at higher redshift.

The final sample contains 2930 spectroscopic redshifts, 
mainly from ASTRODEEP \citep{Merlin2021ASTRODEEP, Merlin2024ASTRODEEPJWST}, the Australian Dark Energy Survey (OzDES; \citealt{Lidman2020OzDES}), VIMOS spectroscopy of the Great Observatories Origins Deep Survey (GOODS; \citealt{Balestra2010VIMOS}), the VIMOS VLT Deep Survey (VVDS; \citealt{LeFevre2013VVDS}), the NASA/IPAC Extragalactic Database (NED; \citealt{Helou1991NED, NED1}) and CANDELS \citep{Kodra2023}, and 4247 prism or grism redshifts from the PRIsm MUlti-object Survey (PRIMUS; 4184; \citealt{Cool2013PRIMUS}) and 3D-HST (63; \citealt{Momcheva2016_3DHST}).
Throughout, $z^{\rm spec}$ denotes this reference redshift, whether spectroscopic or from prism or grism spectra.
The compilation assigns each redshift a confidence, approximately the probability that it is correct; for prism and grism surveys it is one minus the outlier rate reported by the survey \citep{Zhang2025DP1}. 
All entries in our sample have a confidence of at least 0.85, so no confidence cut is applied. The 954 entries at 0.85 are PRIMUS redshifts of the lower quality class, which \citet{Zhang2025DP1} excluded from training; redshifts of this class have a scatter of 0.022 in $\Delta z/(1+z)$ \citep{Cool2013PRIMUS}, comparable to the photo-$z$ scatter measured here.  We retain them, and report results for the evaluation objects with spectroscopic redshifts in Section~\ref{sec:results-dp2}.

We separated the 7177 objects into three disjoint subsets of 4993, 1136 and 1048 objects (70:15:15). 
The first subset is used to train the base photo-$z$ models, 
the second to train the ensemble layer, 
and the third is reserved for final evaluation. 
The ensemble layer is therefore trained only on predictions for objects not used to fit the base models, and the evaluation subset is used by neither stage. 
The split is stratified: objects are grouped in two-dimensional cells of widths 0.2 in $z^{\rm spec}$ and 0.5\,mag in $i$, and each cell is divided 70:15:15. 
A random split gives subsets with the same distributions in expectation; stratifying removes the sampling fluctuations between the three subsets, which are largest in sparsely populated regions of redshift and magnitude.

Galactic dust corrections were applied to all three subsets using the Schlegel, Finkbeiner \& Davis (SFD) dust map \citep{Schlegel1998SFD}.
We queried $E(B-V)_{\rm SFD}$ at each object position and adopted the recalibrated value $E(B-V) = 0.86\,E(B-V)_{\rm SFD}$, following the 14\% renormalization recommended by \citet{Schlafly2011extinction}. 
Band-dependent extinction corrections were created from the resulting color excess as $A_b = R_b\,E(B-V)$, with $R_b = 4.81$, 3.64, 2.70, 2.06, 1.58 and 1.31 for $ugrizy$ from \citet{Zhang2025DP1}, and subtracted from the magnitudes. 
The $g < 25$ cut is applied to the magnitudes before this correction, which is a few hundredths of a magnitude in this field.
 
A fraction of objects lack photometry in one or more bands: 
7.6\% in $u$ and 6.0\% in $y$ on the evaluation subset, with smaller fractions in $r$ (1.2\%) and $z$ (1.1\%). 
Objects missing $u$-band photometry have $i$ values consistent with the overall sample, but objects missing $z$- or $y$-band photometry are on average \emph{brighter} in $i$ than those with complete photometry (median $i = 20.99$ for objects missing $z$ and $20.84$ for those missing $y$, against $21.38$).

Instead of discarding these objects, which would preferentially remove a distinct subpopulation, we replace each missing magnitude with the band mean measured on the ensemble-training subset and carry a binary indicator column recording which measurements were imputed. The error of a missing magnitude is set to the largest error in that band within the same subset, and adjacent-band colors are computed from the filled magnitudes.
The indicators enter the auxiliary feature set alongside the magnitudes, allowing the second-stage models to discount an imputed band instead of treating it as a measurement. 
This imputation applies only to the ensemble-layer features; the base estimators receive the missing magnitudes unfilled and handle them internally as follows: \textsc{LePhare} omits the band from the fit, \textsc{FlexZBoost} passes it to XGBoost as a missing value, and \textsc{GPz} replaces it with the default limiting magnitude of the Redshift Assessment Infrastructure Layers (RAIL; \citealt{RAIL2026}).
The extendedness flag is missing for 7 of the 1132 ensemble-training objects and 10 of the 1042 evaluation objects; these values are replaced with its median on the ensemble-training subset.
 
Finally, a small number of objects were dropped from the training (four) and evaluation (six) sets because a point estimate from all five models was not available, for reasons detailed in Section~\ref{sec:deepdisc}, thereby ensuring that every ensemble has a common sample for training and evaluation.

Figure~\ref{fig:sample} shows that these objects are scattered across the field, not concentrated in any region. 
The final samples contain 1132 and 1042 objects for training and evaluation respectively; 
the low-redshift regime that motivates this work, $z^{\rm spec} < 0.5$, contains 492 of the 1042 evaluation objects.

\subsection{Base models}
\label{subsec:base}

Our ensemble combines the results of five photometric redshift estimators from three methodological families: 
the template-fitting code \textsc{LePhare} \citep{Arnouts1999LePhare1, Ilbert2006LePhare2}, 
the empirical estimators \textsc{FlexZBoost} \citep{IzbickiLee2017FlexCode, Izbicki2017_FlexZBoost} and \textsc{GPz} \citep{Almosallam2016_GPz}, 
run within the RAIL ecosystem \citep{RAIL2026}\footnote{RAIL v2.0, with \texttt{pz-rail-base} 2.0.7.},
and the image-based estimators \textsc{DeepDISC-photoz} \citep{Merz2025DeepDisc} and \textsc{Mantis Shrimp} \citep{Engle2025Shrimp}. 
The estimators use different information: \textsc{LePhare} compares the photometry with a library of spectral templates, \textsc{FlexZBoost} and \textsc{GPz} learn the relation between Rubin photometry and redshift from the training subset, \textsc{DeepDISC-photoz} uses the Rubin $gri$ images and therefore morphology and blending, and \textsc{Mantis Shrimp} uses ultraviolet, optical and infrared imaging from other surveys. 
Their errors are therefore not expected to be strongly correlated. \textsc{LePhare} and \textsc{FlexZBoost} are run with their RAIL default configurations apart from the redshift grid, \textsc{GPz} with 60 basis functions and 150 iterations in place of the RAIL defaults of 50 and 200, and \textsc{DeepDISC-photoz} with the ResNet-50 photo-$z$ configuration distributed with the code; no hyperparameter search is performed for any of them.

Each base estimator returns a redshift PDF, which may be multimodal due to the color--redshift degeneracies that produce catastrophic outliers, the failure mode this work targets. 
The ensemble requires one point estimate per estimator, which we extract as the mode of each PDF, evaluated on a common $z$ grid over $[0, 0.8]$ with $\Delta z = 0.005$. 
We opt to use the mode instead of the mean and the median because, for a multimodal PDF, both can fall between peaks, at a redshift to which the estimator assigns little probability, whereas the mode always lies at a peak with nonzero probability density. 
However, the mode is quantized to the grid spacing and is less stable than the median for broad, flat-topped PDFs; 
to counter these weaknesses, information on the width and shape of each PDF enters the second stage separately through the PDF summary features. 
The exception is \textsc{Mantis Shrimp}, for which we use the released point estimate, the expectation value of its predicted distribution over $0 < z < 1.6$ (Section~\ref{subsubsec:shrimp}).

\subsubsection{\textsc{FlexZBoost}}

The LSST Dark Energy Science Collaboration (DESC) Photo-$z$ Data Challenge 1 (DC1; \citepDC) compared twelve photo-$z$ PDF estimators on a simulated catalog with a representative training set, identifying \textsc{FlexZBoost} \citep{IzbickiLee2017FlexCode, Izbicki2017_FlexZBoost} as the only one to pass all self-consistency checks.
As a result, it will be included in the official LSST catalogs and is thus also included in this study.
\textsc{FlexZBoost} expands the conditional redshift density in a set of basis functions and predicts the expansion coefficients by regression on the photometry, in the form of the $i$-band magnitude and the five adjacent-band colors. 
Apart from using the common redshift grid defined in Section~\ref{subsec:base}, we use the RAIL default configuration\footnote{\texttt{pz-rail-flexzboost} 2.0.1.}:
a cosine basis of up to 35 terms and XGBoost regression with maximum depth 8. 
\citetDC attribute much of the performance of \textsc{FlexZBoost} to its sharpening parameter. 
The regression is fit on 75\% of the training subset, the remaining 25\% is used to tune the bump-removal threshold and the sharpening parameter (to 0.23 and 1.2), and the regression is then refit on the full training subset.

\subsubsection{\textsc{GPz}}

\textsc{GPz} \citep{Almosallam2016_GPz} is a sparse Gaussian-process regression that predicts a redshift and an object-dependent variance from the six magnitudes and the logarithms of their errors. 
We include it as an empirical estimator of a different form from \textsc{FlexZBoost}, one that returns a redshift with an input-dependent variance, and because it is among the estimators applied to DP1 by \citet{Zhang2025DP1}.
We use 60 basis functions, the \texttt{normal} cost-sensitive-learning option, and 150 iterations; 80\% of the training subset fits the model and the remainder is used for validation.\footnote{\texttt{pz-rail-gpz-v1} 2.0.1.}

\subsubsection{\textsc{LePhare}}

\textsc{LePhare} \citep{Arnouts1999LePhare1, Ilbert2006LePhare2} was chosen as a high-performing template-fitting code.
It compares the observed photometry of each object with a library of redshifted SED templates and derives a redshift PDF from the $\chi^2$ of the fit at each redshift on a grid. 
We use the \texttt{lsst.para} configuration distributed with RAIL,\footnote{\texttt{pz-rail-lephare} 2.0.2 with \textsc{LePhare} 0.3.1.} which includes the 31 COSMOS galaxy templates \citep{Ilbert2009} with Small Magellanic Cloud and Calzetti extinction laws for $0 \le E(B-V) \le 0.5$ and emission lines, together with quasar and stellar libraries. 
No redshift prior and no zero-point recalibration are applied, so \textsc{LePhare} does not use the training subset.

\subsubsection{\textsc{DeepDISC-photoz}}
\label{sec:deepdisc}

\textsc{DeepDISC-photoz} \citep{Merz2025DeepDisc} is built on an instance-segmentation and object-detection framework and predicts a redshift PDF for each detected object from multi-band images, so it can use morphology, size, color gradients and blending, which the catalog-based estimators do not see. 
We retrain it on the DP1 images of the training subset, because its performance depends on the training labels and on the imaging properties of the target data. We use the $g$, $r$ and $i$ images, in cutouts of $72 \times 72$ pixels centered on each object with z-score normalization, and train for 10 epochs.\footnote{\texttt{deepdisc} package, configuration file \texttt{demo\_r50\_btk\_photoz.py}.}
As noted in Section~\ref{sec:data}, objects for which preprocessing produced no image cutout receive no prediction, resulting in the loss of four training set and six evaluation set objects.

\subsubsection{\textsc{Mantis Shrimp}}
\label{subsubsec:shrimp}

To test whether an off-the-shelf image-based estimator adds information to the ensemble without in-domain retraining, we also include \textsc{Mantis Shrimp} \citep{Engle2025Shrimp}, which predicts a redshift PDF from ultraviolet, optical and infrared image cutouts from GALEX, Pan-STARRS, and unWISE, retrieved by its pipeline from the object coordinates. It is the only estimator in the ensemble that uses information outside the Rubin bands.
The publicly released pretrained model requires imaging from all three surveys, which conveniently include the ECDF-S field, so every object in our sample has a prediction, but Pan-STARRS covers only the sky north of declination $-30^\circ$ \citep{Chambers2016PS1}, so this will not hold over much of the Rubin footprint.
The released model covers $0 < z < 1.6$, so its predictions are not restricted to $z \le 0.8$; 282 of the 1048 evaluation objects (27\%), counted before the six without a \textsc{DeepDISC-photoz} prediction are removed, have predictions above 0.8.

\begin{deluxetable*}{llccc}[!t]
\tabletypesize{\footnotesize}
\tablecaption{Feature groups of the auxiliary feature vector $\mathbf{x}_i$, and the number of features from each group used by each second-stage model. \label{tab:features}}
\tablehead{
  \colhead{Group} & \colhead{Contents} & \colhead{Reliability, direct} & \colhead{Residual} & \colhead{Normalizing} \\
  \colhead{} & \colhead{} & \colhead{regression, TabPFN} & \colhead{stacking} & \colhead{flow}
}
\startdata
$\mathbf{x}^{\rm phot}$ & Dereddened magnitudes and their errors (12), adjacent-band colors (5), & 32 & 32 & 17\tablenotemark{a} \\
 & missing-photometry indicators (6), extendedness flag, $i$-band cModel S/N, & & & \\
 & $E(B-V)$ and per-band extinction corrections (9) & & & \\
$\mathbf{x}^{z}$ & Point estimates $z_{ij}$ of the five estimators & 5 & 0 & 5 \\
$\mathbf{x}^{\rm dis}$ & Standard deviation and range of the five estimates (2), pairwise signed & 30 & 2\tablenotemark{b} & 4\tablenotemark{c} \\
 & and absolute differences (20), offset of the \textsc{LePhare} estimate from the & & & \\
 & mean of the other four and standard deviation of those four (2), median of & & & \\
 & the five estimates and difference of each estimate from it (6) & & & \\
$\mathbf{x}^{\rm pdf}$ & For each estimator: $e_-$, $e_+$, widths of the central 68\%, 90\% and 95\% & 40 & 40 & 15\tablenotemark{d} \\
 & intervals, asymmetry index, tail mass and boundary mass (8 per estimator) & & & \\
\hline
Total & (number of features per second-stage model(s)) & 107 & 74 & 41 \\
\enddata
\tablenotetext{a}{Magnitudes, missing-photometry indicators and colors.}
\tablenotetext{b}{Standard deviation and range of the five estimates.}
\tablenotetext{c}{Standard deviation and range, offset of the \textsc{LePhare} estimate, and standard deviation of the other four.}
\tablenotetext{d}{Width of the central 68\% interval, tail mass and boundary mass of each estimator.}
\tablecomments{The PDF summaries are defined in Section~\ref{subsec:ens-methods}.}
\end{deluxetable*}

\subsection{Ensemble methodologies}
\label{subsec:ens-methods}

\begin{deluxetable*}{lllll}[!t]
\tabletypesize{\footnotesize}
\tablecaption{Overview of the second-stage schemes. \label{tab:schemes}}
\tablehead{
  \colhead{Scheme} & \colhead{Inputs} & \colhead{Second-stage target} & \colhead{Output} & \colhead{Section}
}
\startdata
Fixed rules\tablenotemark{a} & $z_{ij}$; PDF widths or masses & None & Mean, median or weighted mean of the $z_{ij}$ & \ref{subsec:fixed} \\
Hard, soft, soft mixture & $\mathbf{x}_i$ & Error of each estimate & Selection or weighted mean of the $z_{ij}$\tablenotemark{b} & \ref{subsec:reliability} \\
Selective & $\mathbf{x}_i$ & Improvement over \textsc{FlexZBoost} & \textsc{FlexZBoost} or one alternative & \ref{subsec:reliability} \\
Residual stacking (HGB, XGB) & $\mathbf{x}'_i$ & Residual of \textsc{FlexZBoost} & Corrected \textsc{FlexZBoost} estimate & \ref{subsec:res_stack} \\
Direct (XGB, RF, SVR) & $\mathbf{x}_i$ & $z^{\rm spec}$ & Redshift & \ref{subsec:direct_meta} \\
TabPFN & $\mathbf{x}_i$ & $z^{\rm spec}$, in context\tablenotemark{c} & Distribution; median as point estimate & \ref{subsec:tabpfn} \\
Normalizing flow & 41 features & Density of $z^{\rm spec}$ & PDF; mode as point estimate & \ref{subsec:flow} \\
\enddata
\tablenotetext{a}{Mean and median of the five estimates, mean of the best two and three, inverse-variance and zConf weighting, and the bias-corrected median.}
\tablenotetext{b}{The soft weights also define the soft-weighted pool of the base PDFs (Equation~\ref{eq:pool}).}
\tablenotetext{c}{TabPFN is not trained; the ensemble-training subset is supplied as context at prediction time.}
\tablecomments{The feature vectors are defined in Table~\ref{tab:features}. All schemes use only the ensemble-training subset; $T$, $\tau_{\rm imp}$, $\sigma_c$ and the TabPFN readout are selected on its tuning subset (Section~\ref{subsec:reliability}). HGB, XGB, RF and SVR denote the HistGradientBoosting, XGBoost, random-forest and support-vector regressors.}
\end{deluxetable*}

For object $i$, base estimator $j$ provides a redshift PDF $p_{ij}(z) \equiv p(z \mid \mathbf{d}_i, m_j)$, conditional on the data $\mathbf{d}_i$ of the object and the model $m_j$, and a point estimate $z_{ij}$ (Section~\ref{subsec:base}). 
The second-stage models operate on these point estimates instead of on the full PDFs. 
The error of a point estimate is a scalar defined for every object, which makes it a simple target to regress, while the shape of each PDF enters through summary features. 
Combining the full PDFs with learned weights is left to future work (Section~\ref{sec:future}). 

The second-stage models take as input an auxiliary feature vector $\mathbf{x}_i = (\mathbf{x}^{\rm phot}_i, \mathbf{x}^{z}_i, \mathbf{x}^{\rm dis}_i, \mathbf{x}^{\rm pdf}_i)$ of 107 features in four groups (Table~\ref{tab:features}): 
photometric features, 
the five point estimates, 
statistics of the disagreement between the estimates, 
and summaries of the five PDFs.

\textsc{LePhare} is the only estimator that does not learn from the training labels, and its failures differ from those of the others (Section~\ref{sec:results-base}); 
its offset from the mean of the four learned estimates, together with the spread of those four, separates disagreement between the two kinds of estimator from disagreement among the learned ones.

The PDF summaries in $\mathbf{x}^{\rm pdf}_i$ are, for each base estimator, the distances $e_-$ and $e_+$ from the median of $p_{ij}$ to the lower and upper bounds of its central 68\% interval, the widths of the central 68\%, 90\% and 95\% intervals, the asymmetry index $(e_+ - e_-)/(e_+ + e_-)$, the tail mass $\int_{0.5}^{0.8} p_{ij}\,dz$, and the boundary mass $\int_{0}^{0.05} p_{ij}\,dz$. 
The photometric features locate an object in color--magnitude space, where the reliability of each estimator varies; the disagreement statistics $\mathbf{x}^{\rm dis}_i$ flag objects on which at least one estimator has failed; and the PDF features record how confident each estimator is in its own estimate.

Most of the schemes below combine the base point estimates as
\begin{equation}
    \hat{z}_i = \sum_j w_{ij}\, z_{ij}\ , 
    \qquad 
    \sum_j w_{ij} = 1\ ,
\label{eq:wsum}
\end{equation}
with weights $w_{ij}$ that depend on the object. 
Per-object selection or weighting of estimators is known in machine learning as dynamic ensemble selection \citep{Cruz2018}. 
The fixed-rule combinations (Section~\ref{subsec:fixed}) set the weights without a second-stage regressor and serve as a baseline reference point. 
The schemes are chosen to separate three sources of gain: averaging alone (the fixed rules, including the zConf weighting of \citet{carrascokind2014}), learned per-object weights on the base estimates (the reliability-weighted ensembles), and a learned model of the redshift itself (residual stacking, direct regression and the flow). 
The effects of the error target, the feature groups and each base estimator are tested in Appendices~\ref{sec:abl-target} and~\ref{app:ablation}.

In the reliability-weighted ensembles (Section~\ref{subsec:reliability}), a regressor predicts the error of each base estimator from the features $\mathbf{x}_i$, and the weights $w_{ij}$ are based on the predicted errors. 
Residual stacking (Section~\ref{subsec:res_stack}) instead learns a correction to a single reference point estimate, 
direct meta-regression (Section~\ref{subsec:direct_meta}) predicts the redshift and optionally a predictive distribution thereof directly from the features $\mathbf{x}_i$, 
and the conditional normalizing flow (Section~\ref{subsec:flow}) predicts a redshift PDF from a subset of the features $\mathbf{x}_i$.
Table~\ref{tab:schemes} summarizes the inputs, targets and outputs of all schemes.

\subsubsection{Fixed-rule combinations}
\label{subsec:fixed}

As baselines for the second-stage models, we evaluate combinations that use no second-stage regressor. 
\begin{itemize}
    \item \emph{Mean and median} 
    The simplest are the mean and the median of the five point estimates.
    \item \emph{Mean of the best two and three} 
    The mean of the best two and three estimators in terms of the lowest $\sigma_{\rm NMAD}$ (Section~\ref{sec:metrics}) on the ensemble-training subset. 
    \item \emph{Inverse-variance weighting} 
    Inverse-variance weighting uses the width of each estimator's own PDF, $w_{ij} \propto \sigma_{ij}^{-2}$, with $\sigma_{ij}$ half the width of the central 68\% interval of $p_{ij}(z)$ and a floor of 0.005. 
    \item \emph{zConf weighting} 
    zConf weighting follows \citet{carrascokind2014}; 
    $w_{ij}$ is proportional to the probability mass of $p_{ij}(z)$ within $z_{ij} \pm \sigma_c (1 + z_{ij})$, with $\sigma_c$ selected on the tuning subset. 
    \item \emph{Bias-corrected median} 
    To test whether a combination gains only by canceling the systematic offsets of the individual estimators, we also take the median after a bias correction. 
    For each estimator, the median residual $z_{ij} - z^{\rm spec}_i$ is measured in bins of width 0.05 in $z_{ij}$ on the training part of the ensemble-training subset and subtracted from $z_{ij}$; bins with fewer than 15 objects use the estimator's overall median residual.
\end{itemize}

As an upper bound reference, the oracle selection takes for each object the base prediction closest to the reference redshift, $z_{ij^*}$ with $j^* = \arg\min_j |z_{ij} - z^{\rm spec}_i|$. 
It uses $z^{\rm spec}_i$ and is not achievable; 
it bounds the performance of any rule that selects one estimator per object, including the hard ensemble.

\subsubsection{Reliability-weighted ensembles} 
\label{subsec:reliability}

In the reliability-weighted ensembles, a regressor for each base estimator $j$ predicts the error of that estimator from the auxiliary features, giving $\hat{E}_{ij}$. 
Estimating the errors of individual photo-$z$ estimates from a spectroscopic training set follows \citet{Oyaizu2008}.
Here the inputs also include the disagreement between the estimators and summaries of their PDFs.

The regressors are \texttt{HistGradientBoostingRegressor} models \citep{pedregosa2011sklearn} with maximum depth 6, learning rate 0.05 and 600 iterations, fit on a random 75\% of the ensemble-training subset. 
The remaining 25\%, the tuning subset, is held out to select the free parameters of the combination rules below. 
We consider four definitions of the error: 
the absolute error,
\begin{equation}
    E_{ij}^{\mathrm{abs}} = \left| z_{ij} - z_i^{\mathrm{spec}} \right|,
\label{eq:err_abs}
\end{equation}
the normalized absolute error,
\begin{equation}
    E_{ij}^{\mathrm{norm}} = \frac{\left| z_{ij} - z_i^{\mathrm{spec}} \right|}{1 + z_i^{\mathrm{spec}}},
\label{eq:err_norm}
\end{equation}
the absolute error clipped at $E_{\max} = 0.5$,
\begin{equation}
    E_{ij}^{\mathrm{abs,clip}} = \min\!\left( \left| z_{ij} - z_i^{\mathrm{spec}} \right|,\ E_{\max} \right),
\label{eq:err_abs_clip}
\end{equation}
and the logarithm of the normalized absolute error,
\begin{equation}
    E_{ij}^{\mathrm{lognorm}} = \ln\!\left( E_{ij}^{\mathrm{norm}} + \epsilon \right), \qquad \epsilon = 10^{-3}.
\label{eq:err_lognorm}
\end{equation}
We use $E^{\rm lognorm}$ throughout; Appendix~\ref{sec:abl-target} compares the four. Because $E^{\rm lognorm}$ is negative, its predictions are mapped back to the normalized error before use, $\hat{E}_{ij} = \max[\exp(\hat{E}^{\rm lognorm}_{ij}) - \epsilon,\ 0]$, so that $\hat{E}_{ij}$ is in units of $|\Delta z|/(1+z)$ in all the rules below.

\paragraph{Hard and soft ensemble.}
The hard ensemble takes the estimate of the estimator with the lowest predicted error,
\begin{equation}
    \hat{z}_i = z_{i,\arg\min_j \hat{E}_{ij}}.
\label{eq:hardens}
\end{equation}
The soft ensemble averages all five estimates (Equation~\ref{eq:wsum}) with weights given by an inverse power of the predicted error,
\begin{equation}
    w_{ij} = \frac{(\hat{E}_{ij} + \delta)^{-p}}{\sum_k (\hat{E}_{ik} + \delta)^{-p}},
\label{eq:softens}
\end{equation}
with $p = 2$ and $\delta = 10^{-3}$; $\delta$ prevents a near-zero predicted error from taking all the weight.

\paragraph{Soft mixture.}
The soft mixture uses a softmax of the predicted errors with temperature $T$,
\begin{equation}
    w_{ij} = \frac{\exp(-\hat{E}_{ij}/T)}{\sum_k \exp(-\hat{E}_{ik}/T)}.
\label{eq:softmix}
\end{equation}
Before normalization, each weight is set to at least $10^{-6}$ of the largest weight for that object, so that no estimator is excluded entirely. $T$ is in the units of $\hat{E}_{ij}$. 
As $T \to 0$ the soft mixture approaches the hard ensemble, and as $T \to \infty$ the equal-weight mean. 
We select $T$ from $\{0.001, 0.005, 0.01, 0.02, 0.05, 0.08, 0.1, 0.12, 0.15\}$ by minimizing $\sigma_{\rm NMAD}$ (Section~\ref{sec:metrics}) on the tuning subset, which gives $T = 0.08$.

\paragraph{Selective ensemble.}

The selective ensemble keeps the estimate of a baseline estimator $f$, \textsc{FlexZBoost}, the strongest base estimator on the ensemble-training subset (Table~\ref{tab:base_fit}; Section~\ref{subsec:res_stack}), unless another estimator is predicted to be more accurate by a margin. 
Notably, instead of using $\hat{E}_{ij}$, for each alternative estimator $j \neq f$, a separate regressor with the same settings predicts the improvement
\begin{equation}
    I_{ij} = E^{\rm lognorm}_{if} - E^{\rm lognorm}_{ij} = \ln \frac{E^{\rm norm}_{if} + \epsilon}{E^{\rm norm}_{ij} + \epsilon},
\label{eq:improve_target}
\end{equation}
which is positive when estimator $j$ is more accurate than the baseline for object $i$. 
With $j_i^\ast = \arg\max_{j \neq f} \hat{I}_{ij}$, the estimate is
\begin{equation}
    \hat{z}_i =
    \begin{cases}
        z_{i j_i^\ast}, & \text{if } \hat{I}_{i j_i^\ast} \ge \tau_{\mathrm{imp}}, \\
        z_{if}, & \text{otherwise.}
    \end{cases}
\label{eq:selectiveens}
\end{equation}
Because $I_{ij}$ is a log ratio, $\tau_{\rm imp}$ is dimensionless; 
$\tau_{\rm imp} = 0.01$ requires a predicted reduction of about 1\% in $E^{\rm norm} + \epsilon$. 
We select $\tau_{\rm imp}$ from $\{0, 0.005, 0.01, 0.02, 0.03, 0.05, 0.1\}$ by minimizing $\sigma_{\rm NMAD}$ on the tuning subset, which gives $\tau_{\rm imp} = 0.01$.

\subsubsection{Residual stacking}
\label{subsec:res_stack}

Residual stacking learns a correction to the baseline estimator $f$, \textsc{FlexZBoost}, selected as the strongest base estimator on the ensemble-training subset by a clear margin in scatter, and second only to \textsc{GPz} in catastrophic outlier rate (Table~\ref{tab:base_fit}). 
Anchoring the correction to the strongest base estimator is also the most demanding choice; 
a residual scheme built on a weaker baseline could show an apparent improvement that merely recovers performance already available from a single existing estimator. 
The regressor is trained on the residual of the baseline, clipped to limit the influence of extreme corrections,
\begin{equation}
    \tilde{r}_i = \mathrm{clip}\!\left(z_i^{\mathrm{spec}} - z_{if},\,-0.5,\,0.5\right),
\label{eq:resid_target}
\end{equation}
and the stacked estimate is
\begin{equation}
    \hat{z}_i = z_{if} + g(\mathbf{x}'_i),
\label{eq:residstack}
\end{equation}
where $g$ is the trained regressor and $\mathbf{x}'_i$ contains $\mathbf{x}^{\rm phot}_i$, $\mathbf{x}^{\rm pdf}_i$, and the standard deviation and range of the five estimates, 74 features in total (Table~\ref{tab:features}).
Unlike the reliability-weighted ensembles, this approach can produce estimates outside the range spanned by the base estimates. 
We fit two regressors on the full ensemble-training subset: 
a \texttt{HistGradientBoostingRegressor} with maximum depth 6, learning rate 0.03, and 600 iterations; 
and an \texttt{XGBRegressor} \citep{chen2016xgboost} with 6000 trees, learning rate 0.01, maximum depth 5, minimum child weight 20, row and column subsampling of 0.8, and L1 and L2 regularization of $10^{-3}$ and 10.

\subsubsection{Direct meta-regression}
\label{subsec:direct_meta}

In direct meta-regression, a regressor $h$ predicts the spectroscopic redshift directly from the auxiliary features,
\begin{equation}
    \hat{z}_i = h(\mathbf{x}_i).
\label{eq:direct_train}
\end{equation}
Unlike the reliability-weighted ensembles, this approach does not estimate errors, and unlike residual stacking, it is not anchored to a single base estimator, so its estimates are not constrained to the range spanned by the base estimates. 
We again fit two regressors:
an \texttt{XGBRegressor} \citep{chen2016xgboost} with 4000 trees, learning rate 0.02, maximum depth 6, minimum child weight 10, row and column subsampling of 0.8, and L1 and L2 regularization of $10^{-3}$ and 5;
and a \texttt{RandomForestRegressor} \citep{breiman2001randomforest} with 800 trees, a minimum of two objects per leaf, and 30\% of the features considered at each split, both on the full ensemble-training subset. 
We also fit a support-vector regressor with a radial-basis-function kernel to the standardized features. 
Five-fold cross-validation on the ensemble-training subset, minimizing the root-mean-square error, is used to select its regularization strength $C \in \{1, 10, 100\}$, insensitivity margin $\epsilon_{\rm SVR} \in \{0.005, 0.02\}$, and kernel width $\gamma \in \{\gamma_{\rm def}, 0.01, 0.1\}$, where $\gamma_{\rm def}$ is the scikit-learn default.

\subsubsection{Tabular foundation model benchmark}
\label{subsec:tabpfn}

As a benchmark, we use TabPFN \citep{Hollmann2025TabPFN}, in version 3.5 \citep{Jaeger2026TabPFN35}, as a direct regressor with the same inputs $\mathbf{x}_i$ and target as the XGBoost and random-forest regressors of Section~\ref{subsec:direct_meta}. 
TabPFN is a transformer pretrained on synthetic datasets to predict the target of a query row from a set of labeled rows supplied with it. 
Such tabular foundation models are fit once, before any task, and are applied to a new dataset without training on it \citep{vanBreugel2024, Qu2025TabICL}; for photometric redshifts they have been benchmarked as conditional density estimators on SDSS galaxies \citep{IzbickiRodrigues2026} and on S-PLUS quasars \citep{Valenca2026}.
The ensemble-training subset is passed to the pretrained model as context at prediction time. 
On the simulated catalog of the DC1 comparison \citepDC, \citet{Dey2026TFMphotoz} found that tabular foundation models, TabPFN among them, estimate photometric redshifts from photometry more accurately than estimators designed for the task. TabPFN returns a predictive distribution for the redshift. 
Because TabPFN predicts the redshift directly and can be given the photometry alone, it also measures how much of the gain of a second-stage model is available without the base estimators; 
Appendix~\ref{app:ablation} varies which base estimators it receives. 
We use the defaults of the \texttt{tabpfn} package (version 10.2.0), without hyperparameter search. 
The point estimate is the median of the predictive distribution, which gave a lower $\sigma_{\rm NMAD}$ on the tuning subset than the mean or the mode, the readout used by \citet{Dey2026TFMphotoz}; 
for this comparison the training part of the ensemble-training subset served as context, and the final predictions use the full ensemble-training subset. 
The predictive distribution is evaluated with the other distributions in Section~\ref{sec:results-pdf}.

\subsubsection{Conditional normalizing-flow ensemble}
\label{subsec:flow}
  
Apart from TabPFN, the second-stage models described above produce either predicted errors or point redshift estimates. 
As a probabilistic alternative fit to our data, we combine the base estimators with a conditional normalizing flow, which models the conditional redshift density $p(z \mid \mathbf{x}_i)$ instead of a single value. 
Because the flow requires a complete conditional feature vector, it is trained and evaluated on the same common sample as the other second-stage schemes (Section~\ref{sec:data}), taking the outputs of the base estimators as inputs, however, it is not a sixth base estimator.

A normalizing flow represents a probability density through an invertible, differentiable map between the variable of interest and a latent variable with a fixed base density \citep{Papamakarios2021}. 
We use the flow to model $p(z \mid \mathbf{x}_i)$, where $z$ is the spectroscopic redshift and $\mathbf{x}_i$ is a reduced feature vector of 41 features (Table~\ref{tab:features});
the point estimates $\mathbf{x}^{z}_i$, the magnitudes, missing-photometry indicators and colors from $\mathbf{x}^{\rm phot}_i$, four of the disagreement statistics, and the 68\% width, tail mass and boundary mass of each base PDF.

We implement the flow using \texttt{pzflow} \citep{Crenshaw2024pzflow}. 
The bijector is a chain of two components. 
A bounding transform first maps the redshift domain $[0, 0.8]$ onto a fixed latent interval $[-4, 4]$, constraining the modeled density to the physical redshift range. 
This is followed by a sequence of rational-quadratic spline coupling transforms, each parameterized by a neural network that takes the conditional features as input. 
We use two coupling layers with $K = 10$ spline knots and conditioning networks of two hidden layers with $64$ units each.

To reduce sensitivity to initialization and stabilize the density estimate, we train an ensemble of $M = 8$ flows with independent random initializations. 
The ensemble conditional density is the mean of the member densities, 
\begin{equation}
p(z \mid \mathbf{x}_i) = \frac{1}{M} \sum_{n=1}^{M} p_n(z \mid \mathbf{x}_i).
\end{equation}
Each flow is trained by maximum likelihood on an $80\!:\!20$ train--validation split of the ensemble-training subset, using the Adam optimizer \citep{Kingma2015} with a constant learning rate of $3\times10^{-3}$ and a batch size of 32. 
Training runs for up to 400 epochs with early stopping (patience 25 epochs), retaining the parameters that minimize the validation loss. 
The optimizer, learning rate, and batch size were selected by comparing five optimizers on the validation loss (Appendix~\ref{app:optimizer}), and the other parameters were chosen in a manner consistent with the findings of \citet{2025ApJ...985..227S}.

At inference, we evaluate the ensemble posterior on a fixed grid spanning
$[0, 0.8]$ with spacing $\Delta z = 0.005$. 
Each posterior is set to zero where undefined, clipped to non-negative values, and normalized to unit integral by trapezoidal quadrature. 
We adopt the posterior mode as the point estimate,
\begin{equation}
    \hat{z}_i = \operatorname*{arg\,max}_{z}\, p(z \mid \mathbf{x}_i),
\end{equation}
evaluated on the shared grid.

\begin{figure*}[!t]
\includegraphics[width=\textwidth]{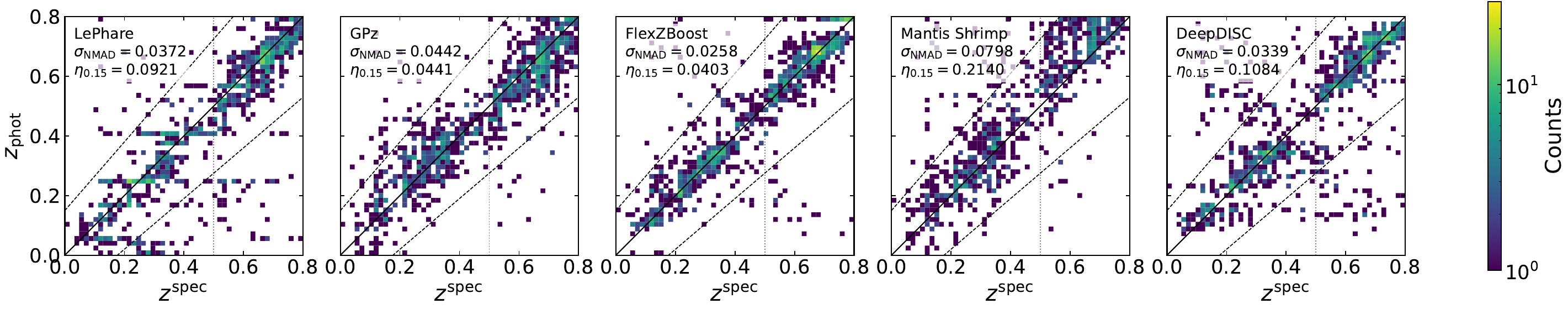}
\caption{Two-dimensional histograms comparing photometric redshift to spectroscopic redshift for the five base estimators on the held-out evaluation sample. 
The solid line is the identity relation and the dashed lines bound $|\Delta z_{\rm norm}| = 0.15$; the dotted vertical line marks the boundary of the low-redshift regime. 
Each panel is annotated with the global scatter and catastrophic outlier rate. 
The color scale is logarithmic in counts per bin. \label{fig:base}}
\end{figure*} 

\subsection{Evaluation metrics}
\label{sec:metrics}

Following the findings of \citetDC and \citet{crafford2026diagnosingeffectsspectroscopictraining}, it is essential to employ multiple metrics when evaluating photo-$z$ estimator performance.
All metrics are reported both globally and restricted to the low-redshift regime $z^{\rm spec} < 0.5$, and as a function of spectroscopic redshift to identify regimes where particular models or ensemble strategies gain or lose performance.

We begin with a standard set of summary statistics computed on the normalized residual $\Delta z_{\mathrm{norm}} = (z_{\mathrm{phot}} - z^{\mathrm{spec}}) / (1 + z^{\mathrm{spec}})$. 
The bias is defined as the mean residual,
\begin{equation}
    \mathrm{bias} = \langle \Delta z_{\mathrm{norm}} \rangle,
\label{eq:bias}
\end{equation}
and the scatter is quantified throughout by the normalized median absolute deviation,
\begin{equation}
    \sigma_{\mathrm{NMAD}} = 1.4826 \times \mathrm{median}\!\left(|\Delta z_{\mathrm{norm}} - \mathrm{median}(\Delta z_{\mathrm{norm}})|\right),
\label{eq:nmad}
\end{equation}
which is robust to outliers. 
The catastrophic outlier rate is defined as the fraction of objects with $|\Delta z_{\mathrm{norm}}| > 0.15$,
\begin{equation}
    \eta_{0.15} = \frac{1}{N}\sum_{i=1}^{N} \mathbf{1}\!\left[|\Delta z_{\mathrm{norm},i}| > 0.15\right].
\label{eq:outlier}
\end{equation}
We also report $\sigma_{68}$, the 68th percentile of $|\Delta z_{\rm norm}|$. 

We also evaluate the redshift PDFs. 
The weights of the soft ensemble (Equation~\ref{eq:softens}) define a combined PDF for each object, the linear pool
\begin{equation}
    p_i^{\rm pool}(z) = \sum_j w_{ij}\, p_{ij}(z).
\label{eq:pool}
\end{equation}
We compare this soft-weighted pool with the equal-weight pool ($w_{ij} = 1/5$), the PDF of the estimator selected by the hard ensemble, the five base PDFs, the posterior of the normalizing flow, and the predictive distribution of TabPFN. 
All distributions are evaluated on a grid over $0 \le z \le 0.8$ with $\Delta z = 0.005$. 

For each distribution, the CDF $F_i(z)$ is the cumulative trapezoidal integral of $p_i(z)$ over the grid, divided by its value at $z = 0.8$, so that $F_i(0) = 0$ and $F_i(0.8) = 1$; 
between grid points, $F_i$ is interpolated linearly. 
The CDF of a pool is the weighted sum of the component CDFs. 
For TabPFN, $F_i$ is interpolated linearly between quantiles of its predictive distribution at 207 levels, from 0.005 to 0.995 in steps of 0.005 together with $10^{-6}$, $10^{-5}$, $10^{-4}$, $10^{-3}$ and their complements, and renormalized on $[0, 0.8]$ in the same way.
The \textsc{Mantis Shrimp} CDFs are interpolated onto this grid and renormalized in the same way given that their PDFs extend beyond $z = 0.8$. 
This removes a median of 7.6\% of the probability mass per object, and more than half of the mass for 269 of the 1042 evaluation objects.

Calibration is assessed with the probability integral transform (PIT),
\begin{equation}
    \mathrm{PIT}_i = F_i(z^{\rm spec}_i) = \int_0^{z^{\rm spec}_i} p_i(z)\, dz,
\label{eq:pit}
\end{equation}
evaluated by linear interpolation of $F_i$ at $z^{\rm spec}_i$. 
For calibrated PDFs, the PIT values are uniformly distributed on $[0, 1]$ \citep{Polsterer2016}. 
A U-shaped PIT distribution indicates over-confident PDFs, and a PIT distribution peaked at 0.5 indicates over-dispersed PDFs \citepDC. 
We quantify departures from uniformity with two statistics of the empirical distribution function of the PIT values, $\hat{G}(u) = N^{-1} \sum_i \mathbf{1}(\mathrm{PIT}_i \le u)$: the Kolmogorov--Smirnov distance \citep{Kolmogorov1933, Smirnov1948}
\begin{equation}
    D_{\rm KS} = \sup_{0 \le u \le 1} \left| \hat{G}(u) - u \right|,
\label{eq:ks}
\end{equation}
and the Cram\'er--von Mises (CvM) statistic \citep{Cramer1928}
\begin{equation}
\begin{split}
    T_{\rm CvM} &= N \int_0^1 \left[ \hat{G}(u) - u \right]^2 du \\
                &= \frac{1}{12N} + \sum_{k=1}^{N} \left( \frac{2k - 1}{2N} - \mathrm{PIT}_{(k)} \right)^2 ,
\end{split}
\label{eq:cvm}
\end{equation}
where $\mathrm{PIT}_{(k)}$ is the $k$-th smallest of the $N$ PIT values. 
We compare each statistic with its asymptotic 5\% critical value for uniform PIT values, $1.36/\sqrt{N}$ for $D_{\rm KS}$ and 0.46 for $T_{\rm CvM}$ \citep{Stephens1974}, where a larger value rejects uniformity at the 5\% significance level.

Overall probabilistic predictive performance is evaluated using the continuous ranked probability score \citep{GneitingRaftery2007},
\begin{equation}
    \mathrm{CRPS}_i = \int_0^{0.8} \left[ F_i(z) - \mathbf{1}(z \ge z^{\rm spec}_i) \right]^2 dz,
\label{eq:crps}
\end{equation}
averaged over objects, with units of redshift, where lower values are better. 
The integral is evaluated with the trapezoidal rule on the grid, with $z^{\rm spec}_i$ added as a node so that the step of the indicator function is located exactly.

\begin{deluxetable*}{lcccccccc}[!t]
\tabletypesize{\footnotesize}
\tablecolumns{9}
\tablecaption{Photometric redshift performance on the held-out evaluation sample, where 
superscripts and subscripts give the distance from the point value to the 84th and 16th percentiles of 2000 bootstrap resamples of the evaluation sample, in units of $10^{-4}$, 
the $z^{\rm spec} < 0.5$ columns are resampled separately, 
arrows indicate the direction of better performance ($\to 0$ denotes a signed quantity whose optimal value is zero), and 
boldface marks the best value in the $\sigma_{\rm NMAD}$, $\eta_{0.15}$ and $\sigma_{68}$ columns, excluding oracle selection. 
Left: all objects ($N = 1042$). 
Right: the low-redshift regime ($N = 492$). \label{tab:main}}
\tablehead{
  \colhead{} & \multicolumn{4}{c}{All $z$} & \multicolumn{4}{c}{$z^{\rm spec} < 0.5$} \\
  \colhead{Method} &
  \colhead{$\langle \Delta z_{\rm norm} \rangle \to 0$} & \colhead{$\sigma_{\rm NMAD}\,\downarrow$} & \colhead{$\eta_{0.15}\,\downarrow$} & \colhead{$\sigma_{68}\,\downarrow$} &
  \colhead{$\langle \Delta z_{\rm norm} \rangle \to 0$} & \colhead{$\sigma_{\rm NMAD}\,\downarrow$} & \colhead{$\eta_{0.15}\,\downarrow$} & \colhead{$\sigma_{68}\,\downarrow$}
}
\startdata
\cutinhead{Base models}
LePhare                             & $-0.0206^{+25}_{-28}$ & $0.0372^{+15}_{-15}$ & $0.0921^{+86}_{-77}$ & $0.0448^{+20}_{-21}$ & $-0.0106^{+42}_{-43}$ & $0.0494^{+32}_{-30}$ & $0.1118^{+142}_{-142}$ & $0.0604^{+48}_{-33}$ \\
GPz                                 & $0.0023^{+22}_{-21}$ & $0.0442^{+19}_{-18}$ & $0.0441^{+67}_{-58}$ & $0.0486^{+16}_{-23}$ & $0.0271^{+37}_{-37}$ & $0.0561^{+34}_{-32}$ & $0.0671^{+102}_{-102}$ & $0.0599^{+25}_{-31}$ \\
FlexZBoost                          & $0.0056^{+21}_{-21}$ & $0.0258^{+13}_{-12}$ & $0.0403^{+58}_{-58}$ & $0.0292^{+13}_{-14}$ & $0.0191^{+35}_{-37}$ & $0.0314^{+20}_{-27}$ & $0.0488^{+102}_{-102}$ & $0.0362^{+35}_{-24}$ \\
Mantis Shrimp                       & $0.0894^{+48}_{-47}$ & $0.0798^{+39}_{-36}$ & $0.2140^{+125}_{-125}$ & $0.1072^{+36}_{-48}$ & $0.0943^{+89}_{-80}$ & $0.0772^{+42}_{-59}$ & $0.2053^{+183}_{-163}$ & $0.0927^{+42}_{-51}$ \\
DeepDISC-photoz                     & $0.0035^{+33}_{-31}$ & $0.0339^{+17}_{-17}$ & $0.1084^{+96}_{-96}$ & $0.0429^{+27}_{-26}$ & $0.0342^{+54}_{-53}$ & $0.0476^{+53}_{-44}$ & $0.1321^{+163}_{-163}$ & $0.0607^{+47}_{-44}$ \\
\cutinhead{Fixed-rule combinations}
Mean, all five                      & $0.0160^{+20}_{-20}$ & $0.0330^{+19}_{-11}$ & $0.0451^{+67}_{-67}$ & $0.0396^{+22}_{-16}$ & $0.0328^{+36}_{-35}$ & $0.0465^{+24}_{-38}$ & $0.0752^{+122}_{-122}$ & $0.0499^{+29}_{-28}$ \\
Mean, best two                      & $0.0046^{+22}_{-22}$ & $0.0287^{+15}_{-12}$ & $0.0624^{+77}_{-77}$ & $0.0360^{+24}_{-14}$ & $0.0267^{+37}_{-37}$ & $0.0397^{+41}_{-30}$ & $0.0854^{+122}_{-122}$ & $0.0486^{+63}_{-48}$ \\
Mean, best three                    & $-0.0038^{+19}_{-21}$ & $0.0286^{+12}_{-14}$ & $0.0393^{+58}_{-58}$ & $0.0361^{+31}_{-19}$ & $0.0142^{+33}_{-34}$ & $0.0380^{+40}_{-40}$ & $0.0488^{+102}_{-102}$ & $0.0505^{+28}_{-32}$ \\
Median, all five                    & $0.0071^{+18}_{-18}$ & $0.0242^{+11}_{-16}$ & $0.0278^{+48}_{-48}$ & $0.0292^{+11}_{-16}$ & $0.0213^{+31}_{-30}$ & $0.0352^{+29}_{-25}$ & $0.0386^{+81}_{-81}$ & $0.0393^{+18}_{-18}$ \\
Median, bias-corrected              & $0.0043^{+18}_{-17}$ & $0.0271^{+11}_{-16}$ & $0.0298^{+48}_{-48}$ & $0.0304^{+12}_{-12}$ & $0.0218^{+31}_{-31}$ & $0.0368^{+26}_{-27}$ & $0.0427^{+102}_{-81}$ & $0.0394^{+20}_{-21}$ \\
Inverse-variance weighted           & $0.0099^{+26}_{-25}$ & $0.0249^{+12}_{-14}$ & $0.0480^{+67}_{-67}$ & $0.0291^{+14}_{-13}$ & $0.0219^{+47}_{-42}$ & $0.0326^{+22}_{-26}$ & $0.0671^{+122}_{-102}$ & $0.0386^{+22}_{-23}$ \\
zConf weighted                      & $0.0102^{+20}_{-20}$ & $0.0270^{+14}_{-15}$ & $0.0374^{+58}_{-58}$ & $0.0331^{+16}_{-17}$ & $0.0252^{+36}_{-33}$ & $0.0369^{+31}_{-22}$ & $0.0589^{+102}_{-102}$ & $0.0426^{+26}_{-21}$ \\
\cutinhead{Reliability-weighted ensembles}
Hard                                & $0.0034^{+18}_{-18}$ & $0.0237^{+11}_{-13}$ & $0.0269^{+48}_{-48}$ & $0.0280^{+17}_{-13}$ & $0.0133^{+31}_{-30}$ & $0.0302^{+27}_{-27}$ & $0.0386^{+102}_{-81}$ & $0.0341^{+23}_{-15}$ \\
Soft                                & $0.0043^{+16}_{-17}$ & $0.0213^{+11}_{-10}$ & $0.0240^{+48}_{-48}$ & $0.0248^{+16}_{-10}$ & $0.0152^{+29}_{-28}$ & $\mathbf{0.0288}^{+21}_{-21}$ & $0.0346^{+81}_{-81}$ & $\mathbf{0.0326}^{+23}_{-10}$ \\
Soft mixture ($T = 0.08$)           & $0.0054^{+17}_{-17}$ & $0.0237^{+9}_{-15}$ & $0.0259^{+48}_{-48}$ & $0.0271^{+12}_{-12}$ & $0.0175^{+29}_{-27}$ & $0.0333^{+22}_{-25}$ & $0.0346^{+81}_{-81}$ & $0.0378^{+22}_{-21}$ \\
Selective ($\tau_{\rm imp} = 0.01$) & $0.0042^{+18}_{-18}$ & $0.0248^{+7}_{-12}$ & $0.0288^{+48}_{-48}$ & $0.0267^{+13}_{-9}$ & $0.0143^{+30}_{-30}$ & $0.0297^{+23}_{-19}$ & $0.0427^{+102}_{-81}$ & $0.0332^{+22}_{-22}$ \\
\cutinhead{Other second-stage schemes}
Residual stacking (HGB)             & $0.0034^{+19}_{-20}$ & $0.0291^{+12}_{-14}$ & $0.0384^{+58}_{-58}$ & $0.0330^{+11}_{-17}$ & $0.0170^{+32}_{-33}$ & $0.0363^{+28}_{-20}$ & $0.0528^{+102}_{-102}$ & $0.0413^{+27}_{-43}$ \\
Residual stacking (XGB)             & $0.0031^{+20}_{-20}$ & $0.0301^{+10}_{-15}$ & $0.0403^{+67}_{-58}$ & $0.0340^{+10}_{-10}$ & $0.0170^{+32}_{-33}$ & $0.0365^{+38}_{-15}$ & $0.0589^{+102}_{-102}$ & $0.0434^{+25}_{-22}$ \\
Direct meta-regression (XGB)        & $0.0019^{+17}_{-17}$ & $0.0260^{+15}_{-9}$ & $0.0307^{+48}_{-48}$ & $0.0303^{+14}_{-15}$ & $0.0140^{+30}_{-28}$ & $0.0383^{+22}_{-29}$ & $0.0427^{+102}_{-102}$ & $0.0415^{+18}_{-35}$ \\
Direct meta-regression (RF)         & $0.0010^{+17}_{-17}$ & $0.0255^{+11}_{-12}$ & $0.0269^{+48}_{-48}$ & $0.0291^{+13}_{-15}$ & $0.0152^{+29}_{-28}$ & $0.0370^{+15}_{-24}$ & $0.0386^{+81}_{-81}$ & $0.0392^{+20}_{-23}$ \\
Direct meta-regression (SVR)             & $0.0049^{+19}_{-19}$ & $0.0303^{+11}_{-15}$ & $0.0384^{+58}_{-58}$ & $0.0351^{+20}_{-11}$ & $0.0240^{+33}_{-35}$ & $0.0417^{+25}_{-30}$ & $0.0589^{+102}_{-102}$ & $0.0453^{+28}_{-34}$ \\
Conditional normalizing flow        & $0.0020^{+19}_{-19}$ & $0.0272^{+11}_{-13}$ & $0.0307^{+58}_{-48}$ & $0.0301^{+16}_{-17}$ & $0.0081^{+33}_{-33}$ & $0.0345^{+22}_{-19}$ & $0.0427^{+102}_{-102}$ & $0.0354^{+35}_{-10}$ \\
\cutinhead{Tabular foundation model benchmark}
TabPFN                              & $0.0018^{+16}_{-17}$ & $\mathbf{0.0204}^{+10}_{-8}$ & $\mathbf{0.0221}^{+48}_{-48}$ & $\mathbf{0.0246}^{+11}_{-12}$ & $0.0080^{+31}_{-30}$ & $0.0298^{+19}_{-26}$ & $\mathbf{0.0305}^{+81}_{-81}$ & $0.0342^{+26}_{-24}$ \\
\cutinhead{Reference (uses $z^{\rm spec}$; not achievable)}
Oracle selection                    & $0.0022^{+9}_{-9}$ & $0.0085^{+4}_{-4}$ & $0.0077^{+29}_{-29}$ & $0.0102^{+5}_{-4}$ & $0.0057^{+17}_{-16}$ & $0.0106^{+8}_{-8}$ & $0.0122^{+41}_{-41}$ & $0.0129^{+7}_{-8}$ \\
\enddata
\tablecomments{Fixed-rule combinations (lacking a second-stage regressor): 
the mean and the median of the five base predictions; 
the mean of the two and of the three estimators with the lowest global $\sigma_{\rm NMAD}$ on the ensemble-training subset (FlexZBoost and DeepDISC-photoz; FlexZBoost, DeepDISC-photoz, and LePhare); 
the median after subtracting from each estimator its median residual in bins of width 0.05 in its own $z_{\rm phot}$, measured on the training part of the ensemble-training subset; 
weights $\propto \sigma_{ij}^{-2}$, with $\sigma_{ij}$ half the 68\% width of the PDF of estimator $j$; and weights $\propto$ zConf$_{ij}$ \citep{carrascokind2014}, the PDF mass within $z_{ij} \pm \sigma_c (1 + z_{ij})$, with $\sigma_c = 0.02$. \\
Reliability-weighted ensembles use the $E^{\rm lognorm}$ error target ($\epsilon = 10^{-3}$); 
the soft ensemble uses $p = 2$ and $\delta = 10^{-3}$. 
TabPFN is represented by the median of its predictive distribution and the normalizing flow by its posterior mode; 
$T$, $\tau_{\rm imp}$, $\sigma_c$ and the TabPFN readout were selected on a tuning subset held out of the ensemble-training split. 
Oracle selection takes, for each object, the base prediction closest to $z^{\rm spec}$, bounding any rule that selects one estimator per object. \\
HGB, XGB, RF and SVR denote the HistGradientBoosting, XGBoost, random-forest and support-vector regressors, respectively.}
\end{deluxetable*}

\begin{figure}[!t]
\includegraphics[width=0.85\columnwidth]{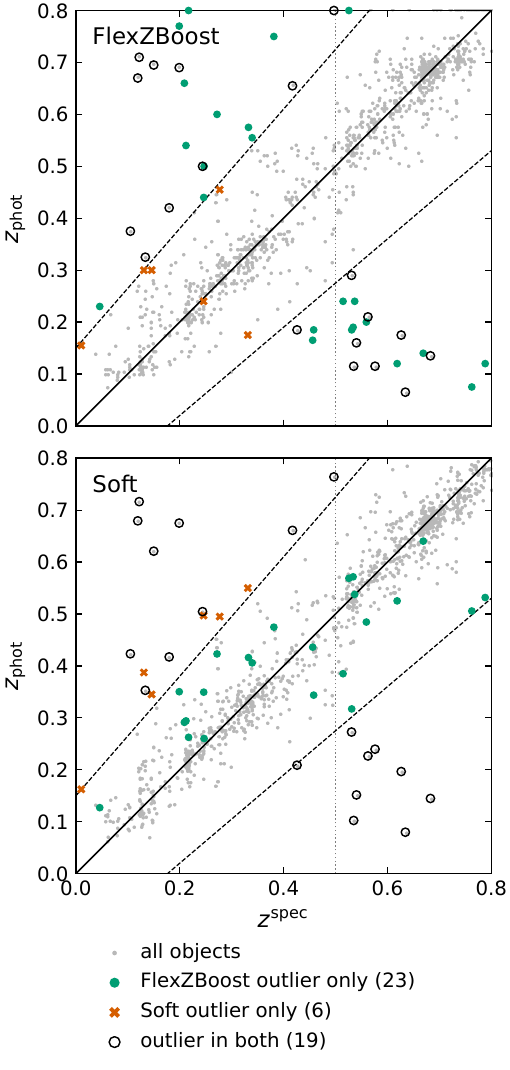}
\caption{Catastrophic outliers ($|\Delta z_{\rm norm}| > 0.15$) of FlexZBoost (top) and the soft ensemble (bottom) on the evaluation sample. 
Each panel shows that estimator's redshift against $z^{\rm spec}$. 
Lines as in Figure~\ref{fig:base}.
Grey points: 
all objects. 
Green circles: 
the 23 FlexZBoost outliers that are not outliers in the soft ensemble. 
Orange crosses: 
the 6 soft-ensemble outliers that are not outliers in FlexZBoost. 
Open circles: 
the 19 objects that are outliers in both. 
The same objects are highlighted in both panels. 
Redshifts above $z_{\rm phot} = 0.8$ are plotted at the upper axis limit. 
One can see that the soft ensemble removes more outliers than it introduces, and 19 of the 42 FlexZBoost outliers remain. 
\label{fig:ens}}
\end{figure}

\begin{figure*}[!t]
\includegraphics[width=\textwidth]{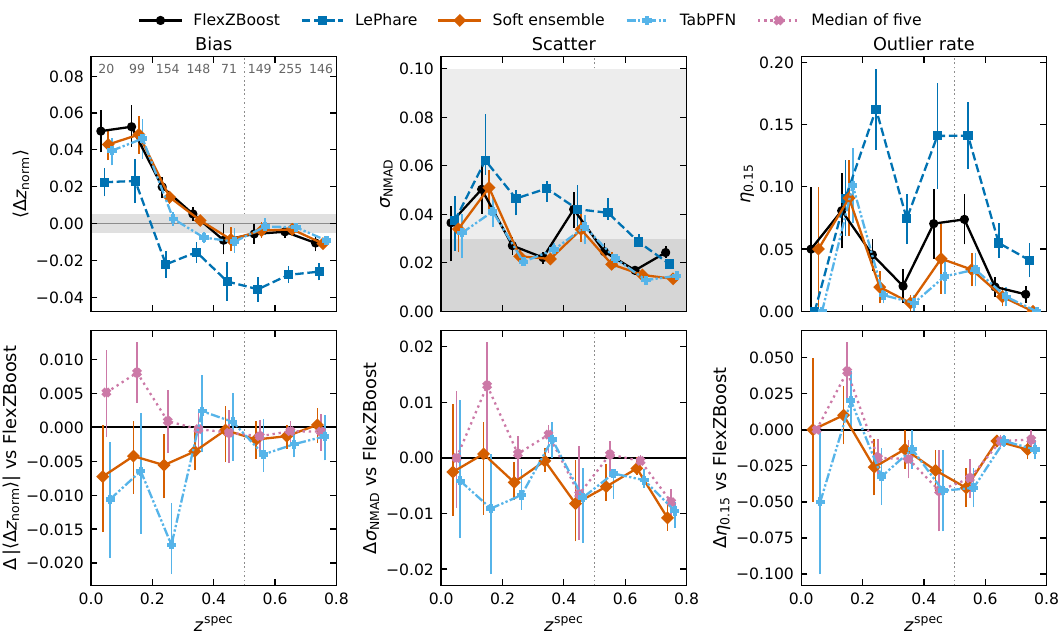}
\caption{Bias, scatter, and catastrophic outlier rate in bins of spectroscopic redshift of width 0.1, with $z^{\rm spec} = 0.5$ indicated by a dotted vertical line and points offset horizontally for legibility, bootstrap 68\% intervals as error bars, LSST Y1 and Y10 requirements on the photo-$z$ mean and scatter \citep{desc_srd} as grey bands for reference only (Section~\ref{sec:results-ens}).
Top: 
FlexZBoost, LePhare, the soft ensemble and TabPFN. 
Bottom: 
the soft ensemble, the median of the five base estimators and TabPFN, each minus FlexZBoost.
In the bottom row the error bars are intervals on the difference itself, from bootstrap resamples that use the same objects for the scheme and for FlexZBoost.
In the bias panel (left) the difference is in $|\langle \Delta z_{\rm norm} \rangle|$, so negative values are improvements in all three panels. 
The number of objects per bin is given at the top of the bias panel; 
bins with fewer than 20 objects are omitted. 
\label{fig:binned}}
\end{figure*}

\section{Results} \label{sec:results}

We report results globally and for the low-redshift regime $z^{\rm spec} < 0.5$, which is the regime this work targets, separating the base model (Section~\ref{sec:results-base}), ensembles (Section~\ref{sec:results-ens}), and direct regression with TabPFN (Section~\ref{sec:results-tabpfn}).
Results for PDFs are also reported separately in Section~\ref{sec:results-pdf}.
Except for the DP2 data (Section~\ref{sec:results-dp2}), all metrics are computed on the 1042-object held-out evaluation subset defined in Section~\ref{sec:data}, using the same objects for base models and ensembles alike. 

\subsection{Base model performance} 
\label{sec:results-base}

Table~\ref{tab:main} lists the five base estimators and Figure~\ref{fig:base} shows $z_{\rm phot}$ against $z^{\rm spec}$ for each. 
FlexZBoost is the strongest individual model, with $\sigma_{\rm NMAD} = 0.0258$ and $\eta_{0.15} = 0.0403$. 
DeepDISC-photoz and LePhare achieve comparable scatter, 0.0339 and 0.0372, but at substantially higher catastrophic outlier rates, 0.1084 and 0.0921. 
GPz has the second-lowest outlier rate, 0.0441, but the second-highest scatter, 0.0442. 
Mantis Shrimp, applied without in-domain retraining, is the weakest on both metrics.

The failure modes are visibly distinct, which is the precondition for object-level combination. 
LePhare shows discrete horizontal loci at $z_{\rm phot} \approx 0.25$ and $z_{\rm phot} \approx 0.4$;
objects spanning a wide range of true redshift are assigned a common template solution, the structured degeneracy anticipated in Section~\ref{sec:intro}. DeepDISC-photoz shows a distinct population at $z_{\rm phot} \lesssim 0.2$ across the full range of $z^{\rm spec}$, together with a cluster of objects at $z^{\rm spec} \approx 0.2$ assigned $z_{\rm phot} \approx 0.6$. 
Mantis Shrimp instead shows a compressed dynamic range, with predictions concentrated near $z_{\rm phot} \approx 0.4$ and $z_{\rm phot} \approx 0.7$ instead of tracking the identity relation, which is the expected signature of applying a pretrained model outside its training domain. 
The empirical tabular models, FlexZBoost and GPz, show scatter about the identity line without comparable localized structure. 

Because these failures have different origins and occupy different regions of the plane, they rarely coincide. 
As the results show, 8 of the 1042 evaluation objects (0.8\%) are catastrophic outliers in all five estimators, against 42 (4.0\%) in FlexZBoost alone, so for 34 of the 42 FlexZBoost outliers at least one other estimator has $|\Delta z_{\rm norm}| \le 0.15$. 
The 0.8\% is the outlier rate of the oracle selection in Table~\ref{tab:main}.

\subsection{Ensemble performance} 
\label{sec:results-ens}

The reliability-weighted schemes and direct meta-regression with TabPFN are the strongest among the ensemble methods, summarized in Table~\ref{tab:main}. 

The hard ensemble, the soft mixture (Equation~\ref{eq:softmix}), and the selective ensemble also reduce the global outlier rate, to 0.0269, 0.0259 and 0.0288, but reduce the scatter by less, to 0.0237, 0.0237 and 0.0248. 
At $z^{\rm spec} < 0.5$ their scatter, 0.0302, 0.0333 and 0.0297, is within 0.002 of that of FlexZBoost.
The soft ensemble (Equation~\ref{eq:softens}) reaches $\sigma_{\rm NMAD} = 0.0213$ and $\eta_{0.15} = 0.0240$, reductions of 17\% and 40\% relative to FlexZBoost (differences $-0.0046$, 95\% interval $-0.0068$ to $-0.0024$, and $-0.0163$, $-0.0269$ to $-0.0067$). 
At $z^{\rm spec} < 0.5$ the soft ensemble reaches 0.0288 and 0.0346 against 0.0314 and 0.0488, reductions of 8\% and 29\%, though neither difference is significant at 95\% ($-0.0026$, $-0.0064$ to $+0.0018$; $-0.0142$, $-0.0325$ to $+0.0041$). 
For comparison, Figure~\ref{fig:ens} shows the 23 FlexZBoost-only outliers, the 19 shared FlexZBoost-soft ensemble outliers, and 6 soft ensemble-only outliers.

Table~\ref{tab:main} also lists combinations that use no second-stage regressor (Section~\ref{subsec:fixed}), which show how much of the gain is available without learned weights. 
Means do not improve on FlexZBoost; 
the mean of all five estimates reaches $\sigma_{\rm NMAD} = 0.0330$ and $\eta_{0.15} = 0.0451$, and the means of the best two and best three estimators reach 0.0287 and 0.0286 in scatter, with outlier rates of 0.0624 and 0.0393. 
The median is robust to a single failing estimator, reducing the catastrophic outlier rate from 0.0403 for FlexZBoost to 0.0278 (difference $-0.0125$, 95\% interval $-0.0211$ to $-0.0038$), 77\% of the reduction reached by the soft ensemble, but reduces the scatter only from 0.0258 to 0.0242, about a third of the corresponding reduction and not significant at 95\%. 
At $z^{\rm spec} < 0.5$ its scatter is higher than that of FlexZBoost, 0.0352 against 0.0314. 
Weighting by zConf (0.0270, 0.0374) or by inverse PDF variance (0.0249, 0.0480) does not improve on the median. 
Correcting each estimator for its redshift-dependent offset before taking the median increases the scatter to 0.0271 (difference $+0.0029$, 95\% interval $+0.0006$ to $+0.0052$) and does not reduce the outlier rate (0.0298).

The soft ensemble improves on the median in scatter by $-0.0029$ (95\% interval $-0.0045$ to $-0.0008$), and by $-0.0064$ ($-0.0105$ to $-0.0028$) at $z^{\rm spec} < 0.5$. 
It improves on the bias-corrected median by $-0.0058$ in scatter ($-0.0079$ to $-0.0033$) and $-0.0058$ in outlier rate ($-0.0115$ to $0.0000$). 
The advantage of the soft ensemble over the fixed rules is therefore not a product of removing per-estimator offsets; 
robust averaging accounts for most of the reduction in outlier rate, and the learned weights for most of the reduction in scatter.
Figure~\ref{fig:binned} resolves these comparisons in bins of spectroscopic redshift. 
The global statistics conceal a strong redshift dependence in the bias. 
FlexZBoost is biased by approximately $+0.05$ at $z^{\rm spec} < 0.2$ and close to zero above $z^{\rm spec} \approx 0.35$, while LePhare is biased by approximately $+0.02$ below $z^{\rm spec} \approx 0.2$ and by $-0.02$ to $-0.04$ above. 

Averaged over the full sample, FlexZBoost and the reliability-weighted ensembles have mean offsets of 0.0034 to 0.0056 ($\pm 0.002$), close to the LSST Y1 requirement of 0.005 \citep{desc_srd}. 
As in \citet{Zhang2025DP1}, this comparison is indicative only. 
The requirement applies to the mean redshift of tomographic bins used for inference, for which the combined estimates are not intended (Section~\ref{sec:intro}), rather than to the mean residual of a spectroscopic sample.
At $z^{\rm spec} < 0.5$, the ensembles reduce the FlexZBoost offset of 0.0191 only to 0.0133--0.0175. 
Most of this offset comes from $z^{\rm spec} < 0.2$, where all five base estimators are biased high (Figure~\ref{fig:binned}). 
The negative offset of LePhare at $z^{\rm spec} < 0.5$ ($-0.0106$) comes mainly from its outliers at $0.2 < z^{\rm spec} < 0.5$, which the ensemble down-weights (mean weight 0.05, against 0.16 on its other objects). 
Because the error targets are absolute residuals, the weights cannot correct an offset shared by most estimators. 
TabPFN, which does not average the base estimates, reduces it further (Section~\ref{sec:results-tabpfn}).

The scatter and the outlier rate improve over different redshift ranges. 
The soft ensemble reduces $\sigma_{\rm NMAD}$ in every bin except $0.1 < z^{\rm spec} < 0.2$, most in $0.4 < z^{\rm spec} < 0.5$ and $0.7 < z^{\rm spec} < 0.8$ (by 0.008 and 0.011). 
Its outlier rate is about half that of FlexZBoost in $0.2 < z^{\rm spec} < 0.6$, which accounts for its global advantage in $\eta_{0.15}$. 
In $0.1 < z^{\rm spec} < 0.2$, where the outlier rate of FlexZBoost peaks (0.081), neither the soft nor the hard ensemble improves on it (0.091 and 0.101). 
Half of these failures are shared: 4\% of objects in this bin are outliers in all five estimators. 
For the other half, the reliability layer does not identify the failing estimator: 
below $z^{\rm spec} = 0.2$, the soft weights of FlexZBoost, LePhare and GPz are no lower on their own outliers than on their other objects. 
Both conditions discussed in Section~\ref{subsec:limit-ens} therefore fail in this bin.

Weighted averaging outperforms selection. 
The soft ensemble has a lower outlier rate ($-0.0029$; $-0.0067$ to $0.0000$) than the hard ensemble and lower scatter (difference $-0.0024$, 95\% interval $-0.0041$ to $-0.0005$), overall and under each of the four error targets (Table~\ref{tab:target}). 
At $z^{\rm spec} < 0.5$ the differences have the same sign but are not significant. 
The hard rule depends on the ranking $\arg\min_j \hat{E}_{ij}$ and therefore inherits every error in that ranking, whereas weighted averaging suppresses them. 
\citet{carrascokind2014} found the same ordering on DEEP2 data, where selecting one code per cell of a self-organizing map performed worse than Bayesian combination of all three codes. 
The soft mixture does not share this advantage, as its scatter equals that of the hard ensemble globally, 0.0237, and is higher at $z^{\rm spec} < 0.5$, 0.0333 against 0.0302.

Apart from TabPFN (Section~\ref{sec:results-tabpfn}), none of the second-stage schemes outside the reliability-weighted family matches them, and several do not improve on FlexZBoost at all. 
Direct meta-regression reaches 0.0255 with a random forest and 0.0260 with XGBoost, both worse than the soft rules on scatter, however the random forest is comparable on outlier rate at 0.0269, while XGBoost is worse at 0.0307. 
Residual stacking is worse than FlexZBoost in scatter under either second-stage regressor (0.0291 and 0.0301 respectively) while matching or marginally improving on its outlier rate (0.0384 and 0.0403 respectively), and support-vector regression is worse still in scatter (0.0303). 
All of these are shown in Figure~\ref{fig:sweep} rather than Figure~\ref{fig:binned}.

The conditional normalizing flow, the probabilistic alternative of Section~\ref{subsec:flow}, reaches $\sigma_{\rm NMAD} = 0.0272$ and $\eta_{0.15} = 0.0307$ with its posterior mode, both higher than for the soft ensemble. 
However, neither difference is significant at 95\% relative to FlexZBoost ($+0.0013$, $-0.0015$ to $+0.0040$; $-0.0096$, $-0.0202$ to $+0.0010$), something explored further in Section~\ref{subsec:limit-ens}. 
Figure~\ref{fig:sweep} in Appendix~\ref{app:allmethods} compares all sixteen methods on a common scale. 

\subsection{Direct regression with TabPFN}
\label{sec:results-tabpfn}

Direct meta-regression with TabPFN reaches $\sigma_{\rm NMAD} = 0.0204$ and $\eta_{0.15} = 0.0221$, reductions of 21\% and 45\% relative to FlexZBoost. 
These are the lowest values in Table~\ref{tab:main} apart from oracle selection, but the differences from the soft ensemble are not significant at 95\% ($-0.0008$, 95\% interval $-0.0026$ to $+0.0010$; $-0.0019$, $-0.0077$ to $+0.0029$), nor at $z^{\rm spec} < 0.5$ ($+0.0009$, $-0.0036$ to $+0.0044$; $-0.0041$, $-0.0163$ to $+0.0061$). 
With the same inputs and target as the random-forest and XGBoost regressors, and with the package defaults, TabPFN has lower scatter than both, by 0.0051 and 0.0056 (95\% intervals $-0.0068$ to $-0.0031$ and $-0.0081$ to $-0.0038$), and by 0.0072 and 0.0085 at $z^{\rm spec} < 0.5$. 
Like the random-forest and XGBoost regressors and the normalizing flow, it recovers one of the 8 objects that are outliers in all five base estimators.

TabPFN differs from the reliability-weighted ensembles mainly in the low-redshift bias, as a direct regressor is not restricted to the range of the base estimates so can correct an offset shared by most of them. 
Its mean offset at $z^{\rm spec} < 0.5$ is 0.0080, comparing favorably against 0.0191 for FlexZBoost and 0.0152 for the soft ensemble (difference in $|\langle \Delta z_{\rm norm} \rangle|$ $-0.0072$, 95\% interval $-0.0101$ to $-0.0040$). 
Below $z^{\rm spec} = 0.2$, Figure~\ref{fig:binned} shows that TabPFN is biased by $+0.040$ to $+0.046$, close to the soft ensemble ($+0.043$ to $+0.048$), where the reduction is driven primarily by $0.2 < z^{\rm spec} < 0.5$.
In $0.2 < z^{\rm spec} < 0.3$ the offset falls from 0.014 for the soft ensemble to 0.003 whereas in $0.3 < z^{\rm spec} < 0.5$ TabPFN is biased low, by $-0.008$ and $-0.010$. 
The negative offset in $0.3 < z^{\rm spec} < 0.4$, where the soft ensemble has an offset of $+0.002$, accounts for about 40\% of the difference in the low-redshift mean, reflecting cancellation between bins rather than a smaller offset in each bin. 
In $0.1 < z^{\rm spec} < 0.2$, where the soft ensemble does not improve on FlexZBoost, TabPFN reduces the scatter from 0.050 to 0.041, but its outlier rate is higher (0.101 against 0.081).

The result of \citet{Dey2026TFMphotoz} on the simulated DC1 catalog (Section~\ref{subsec:tabpfn}) also holds on DP1. 
Given only the photometric features, with the 1132 objects of the ensemble-training subset as context, TabPFN reaches $\sigma_{\rm NMAD} = 0.0212$ and $\eta_{0.15} = 0.0278$. 
Both are consistent with the soft ensemble ($-0.0001$, $-0.0020$ to $+0.0020$; $+0.0038$, $-0.0038$ to $+0.0115$) and lower than for FlexZBoost, which was trained on 4993 objects (differences $-0.0046$, 95\% interval $-0.0070$ to $-0.0023$, and $-0.0125$, $-0.0221$ to $-0.0038$). 
With the photometric features alone, TabPFN also has lower scatter and outlier rate than FlexZBoost at $z^{\rm spec} < 0.5$, by $0.0048$ and $0.0102$, but neither difference is significant at 95\%.
Adding the base-model outputs leaves the scatter and outlier rate unchanged within the uncertainties and reduces the low-redshift bias from 0.0169 to 0.0080 (Appendix~\ref{app:ablation}, Figure~\ref{fig:pfn_ablation}), where most of this reduction comes from \textsc{Mantis Shrimp}, as with photometry and \textsc{Mantis Shrimp} only, the low-redshift bias is 0.0085, consistent with the five-estimator value.

\begin{figure*}[!t]
\centering
\includegraphics[width=0.75\textwidth]{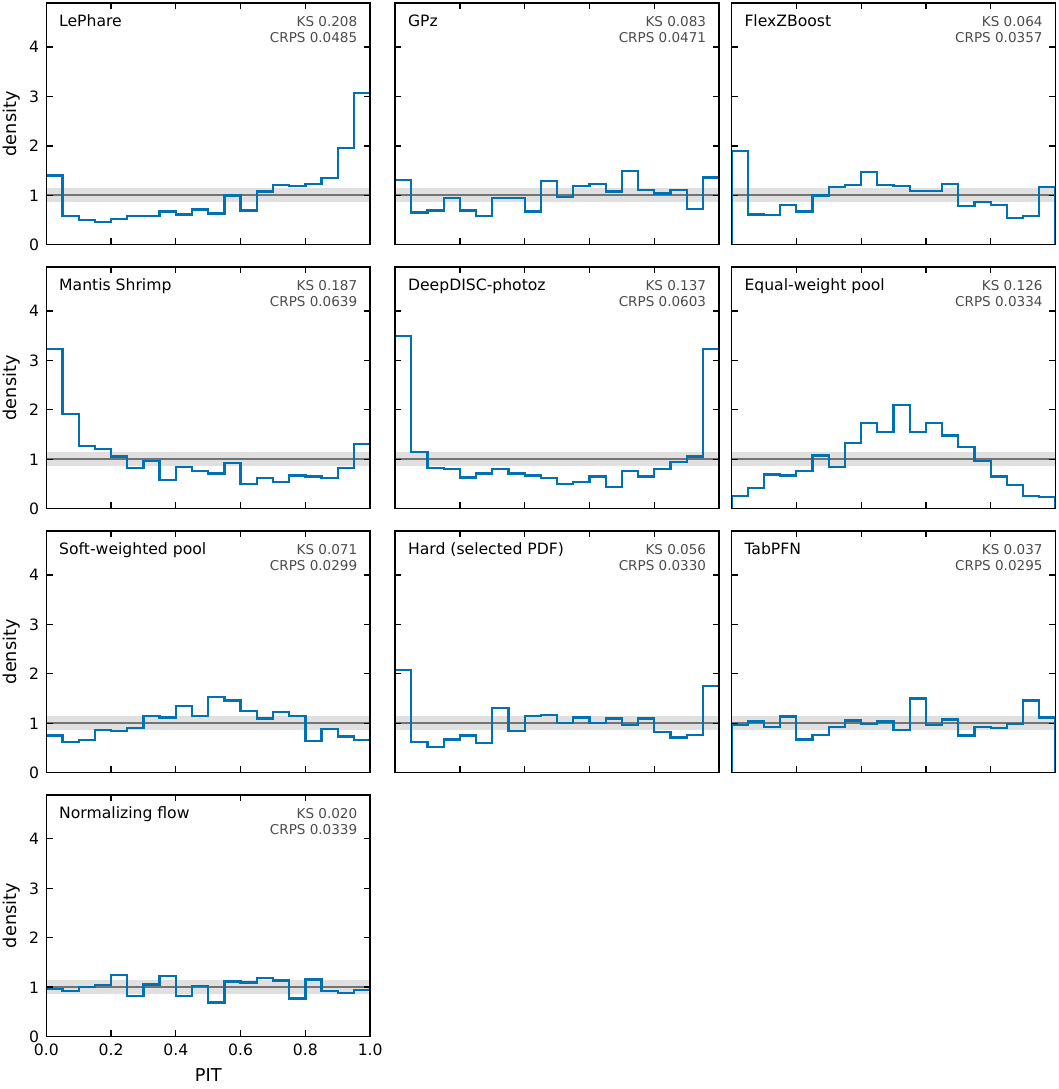}
\caption{Distributions of the probability integral transform (PIT) on the evaluation sample, where the grey band is the expected $1\sigma$ Poisson scatter per bin, and each panel gives the KS distance from uniform and the mean CRPS.
A calibrated distribution gives a flat histogram at unit density (GPz, TabPFN, normalizing flow), a U-shaped PIT distribution indicates over-confident PDFs (LePhare, FlexZBoost, Mantis Shrimp, DeepDISC-photoz, hard (selected PDF)), and a PIT distribution with a central peak indicates over-dispersed PDFs (equal-weight pool, soft-weighted pool). 
 \label{fig:pit}}
\end{figure*}

\begin{deluxetable*}{lcccccccc}[!t]
\tabletypesize{\footnotesize}
\tablecolumns{9}
\tablecaption{PDF-level performance on the held-out evaluation sample $0 \le z \le 0.8$ with boldface indicating the best value in each column, including mean continuous ranked probability score (CRPS);
the Kolmogorov--Smirnov (KS) and Cram\'er--von Mises (CvM) statistics $D_{\rm KS}$ and $T_{\rm CvM}$ of the PIT distribution (Equations~\ref{eq:ks} and \ref{eq:cvm}), respectively; 
and fraction $f_{\rm out}^{\rm PIT}$ of objects with PIT $< 10^{-4}$ or $> 1 - 10^{-4}$.
Left: all objects ($N = 1042$). 
Right: the low-redshift regime ($N = 492$). \label{tab:pit}}
\tablehead{
  \colhead{} & \multicolumn{4}{c}{All $z$} & \multicolumn{4}{c}{$z^{\rm spec} < 0.5$} \\
  \colhead{Distribution} &
  \colhead{CRPS\,$\downarrow$} & \colhead{KS\,$\downarrow$} & \colhead{CvM\,$\downarrow$} & \colhead{$f_{\rm out}^{\rm PIT}$\,$\downarrow$} &
  \colhead{CRPS\,$\downarrow$} & \colhead{KS\,$\downarrow$} & \colhead{CvM\,$\downarrow$} & \colhead{$f_{\rm out}^{\rm PIT}$\,$\downarrow$}
}
\startdata
\cutinhead{Base models}
LePhare                & $0.0485^{+20}_{-21}$ & $0.208$ & $20.09$ & $0.0269^{+48}_{-48}$ & $0.0501^{+30}_{-31}$ & $0.143$ & $4.09$ & $0.0264^{+61}_{-61}$ \\
GPz                    & $0.0471^{+17}_{-16}$ & $0.083$ & $1.92$ & $0.0086^{+29}_{-29}$ & $0.0499^{+26}_{-26}$ & $0.128$ & $4.48$ & $0.0102^{+41}_{-41}$ \\
FlexZBoost             & $0.0357^{+18}_{-17}$ & $0.064$ & $1.22$ & $0.0816^{+77}_{-86}$ & $0.0402^{+28}_{-29}$ & $0.133$ & $3.33$ & $0.0894^{+122}_{-122}$ \\
Mantis Shrimp          & $0.0639^{+23}_{-23}$ & $0.187$ & $15.69$ & $0.0048^{+19}_{-19}$ & $0.0741^{+44}_{-39}$ & $0.155$ & $4.12$ & $0.0081^{+41}_{-41}$ \\
DeepDISC-photoz        & $0.0603^{+27}_{-27}$ & $0.137$ & $8.05$ & $0.0134^{+38}_{-38}$ & $0.0651^{+43}_{-43}$ & $0.192$ & $6.74$ & $0.0020^{+20}_{-20}$ \\
\cutinhead{Combined distributions}
Equal-weight pool      & $0.0334^{+12}_{-12}$ & $0.126$ & $7.44$ & $\mathbf{0}$ & $0.0368^{+22}_{-20}$ & $0.187$ & $4.66$ & $\mathbf{0}$ \\
Soft-weighted pool     & $0.0299^{+15}_{-15}$ & $0.071$ & $1.89$ & $\mathbf{0}$ & $\mathbf{0.0327}^{+25}_{-23}$ & $0.119$ & $1.78$ & $\mathbf{0}$ \\
Hard (selected PDF)    & $0.0330^{+17}_{-16}$ & $0.056$ & $0.64$ & $0.0413^{+58}_{-58}$ & $0.0366^{+26}_{-26}$ & $0.084$ & $0.79$ & $0.0427^{+81}_{-102}$ \\
TabPFN                 & $\mathbf{0.0295}^{+15}_{-15}$ & $0.037$ & $0.39$ & $0.0010^{+10}_{-10}$ & $0.0339^{+24}_{-23}$ & $\mathbf{0.049}$ & $\mathbf{0.31}$ & $0.0020^{+20}_{-20}$ \\
Normalizing flow       & $0.0339^{+15}_{-15}$ & $\mathbf{0.020}$ & $\mathbf{0.06}$ & $0.0019^{+10}_{-10}$ & $0.0384^{+25}_{-24}$ & $0.051$ & $0.32$ & $0.0020^{+20}_{-20}$ \\
\enddata
\tablecomments{The equal-weight and soft-weighted pools are $\sum_j w_{ij}\,p_{ij}(z)$ with $w_{ij} = 1/5$ and with the weights of the soft ensemble. 
The pools have $f_{\rm out}^{\rm PIT} = 0$ because a pool has non-zero density wherever any of its components does. 
A pool's PIT value is extreme only if every component with appreciable weight places $z^{\rm spec}$ in its tail. \\
\textsc{Mantis Shrimp} PDFs have been interpolated onto the restricted range of the shared redshift grid and renormalized.
The hard entry is the PDF of the estimator selected by the hard ensemble. 
The TabPFN entry is its predictive distribution, interpolated from quantiles (Section~\ref{sec:metrics}). 
For CRPS and $f_{\rm out}^{\rm PIT}$, superscripts and subscripts give the distance to the 84th and 16th percentiles of 2000 bootstrap resamples, in units of $10^{-4}$, drawn as in Table~\ref{tab:main}. }
\end{deluxetable*}

\subsection{PDF-level performance}
\label{sec:results-pdf}

Table~\ref{tab:pit} and Figure~\ref{fig:pit} pertain to the redshift PDFs (Section~\ref{sec:metrics}). 
We note that a PIT distribution consistent with uniform shows that the distributions are calibrated on this sample, i.e. self-consistent, not that they are free of the implicit priors, and thus does not necessarily guarantee their suitability for inference (Section~\ref{sec:intro}).

The predictive distribution of TabPFN and the soft-weighted pool have the lowest CRPS, 0.0295 and 0.0299 against 0.0357 for FlexZBoost, though the difference between them is not significant ($-0.0004$, 95\% interval $-0.0017$ to $+0.0009$; at $z^{\rm spec} < 0.5$, $+0.0012$, $-0.0013$ to $+0.0039$). 
For the soft-weighted pool, the difference from FlexZBoost is $-0.0059$ ($-0.0077$ to $-0.0041$), and $-0.0075$ ($-0.0103$ to $-0.0047$) at $z^{\rm spec} < 0.5$, where its CRPS is 0.0327 against 0.0402, lower than that of the equal-weight pool ($-0.0035$; $-0.0045$ to $-0.0023$), the PDF selected by the hard ensemble ($-0.0032$; $-0.0041$ to $-0.0023$), and the normalizing flow ($-0.0040$; $-0.0053$ to $-0.0026$). 
The weights estimated for the point estimate therefore also improve the combined PDF, and at the PDF level weighting outperforms both equal weights and selection over the full range and at low redshift.

The normalizing flow and TabPFN have PIT distributions consistent with uniform. 
For the flow, $D_{\rm KS}$ and $T_{\rm CvM}$ are 0.020 and 0.06, below the 5\% critical values of 0.042 and 0.46 for $N = 1042$, and 0.051 and 0.32 at $z^{\rm spec} < 0.5$, against 0.061 and 0.46. 
For TabPFN they are 0.037 and 0.39, and 0.049 and 0.31 at $z^{\rm spec} < 0.5$. 
The fraction of its PIT values in $[0.25, 0.75]$, which is 0.5 for calibrated PDFs, is 0.50 (0.45 at $z^{\rm spec} < 0.5$), and 0.1\% of objects have $\mathrm{PIT} < 10^{-4}$ or $> 1 - 10^{-4}$. 

The CRPS of the flow, 0.0339, is nevertheless higher than that of the soft-weighted pool, meaning the flow posteriors are calibrated but broader. 
TabPFN is calibrated and has a CRPS as low as that of the pool, and lower than that of the flow ($-0.0044$, 95\% interval $-0.0057$ to $-0.0032$). 
The miscalibration of the base PDFs follows their point-estimate offsets. 
The PIT values of LePhare concentrate near 1 and those of \textsc{Mantis Shrimp} near 0, so their PDFs lie below and above the reference redshift respectively, consistent with mean offsets of $-0.021$ and $+0.089$. 
\textsc{DeepDISC-photoz} has a U-shaped PIT distribution, which indicates over-confident PDFs. 
FlexZBoost places the reference redshift in the extreme tails of its PDF ($\mathrm{PIT} < 10^{-4}$ or $> 1 - 10^{-4}$) for 8.2\% of objects, twice its catastrophic outlier rate.

A linear pool of calibrated components is not itself calibrated and tends to be over-dispersed \citep{GneitingRanjan2013}, with the effect reduced but not removed by soft weights. 
We observe in our experiment that the fraction of PIT values in $[0.25, 0.75]$ is 0.73 for the equal-weight pool and 0.61 for the soft-weighted pool, and both PIT histograms peak at 0.5, indicating the pools are indeed over-dispersed. 
The absence of extreme PIT values in the pools ($f_{\rm out}^{\rm PIT} = 0$) is largely a consequence of their construction, as a pool has non-zero density wherever any component does, so an extreme PIT value requires all five estimators to miss. 
The hard selection keeps a single PDF and thus retains its tails ($f_{\rm out}^{\rm PIT} = 0.041$). Recalibrating the pooled PDFs, for example with a sharpening transformation fit on the tuning subset, is left to future work.

\begin{deluxetable*}{lcccccccc}[!t]
\tabletypesize{\footnotesize}
\tablecolumns{9}
\tablecaption{Models fit on DP1 ECDF-S, applied without refitting to DP2, where $N$ is the number of objects in each sample and boldface marks the best value in each column. 
The ECDF-S, DP1 and ECDF-S, DP2 columns share the same galaxies and reference redshifts, measured in DP1 and in DP2. 
The DP1, spec-$z$ only column is the DP1 evaluation objects with spectroscopic rather than prism or grism redshifts. 
The COSMOS, DP2 column is DP2 objects in the COSMOS field. 
\label{tab:dp2}}
\tablehead{
  \colhead{} & \multicolumn{2}{c}{ECDF-S, DP1} & \multicolumn{2}{c}{ECDF-S, DP2} & \multicolumn{2}{c}{DP1, spec-$z$ only} & \multicolumn{2}{c}{COSMOS, DP2} \\
  \colhead{Method} &
  \colhead{$\sigma_{\rm NMAD}\,\downarrow$} & \colhead{$\eta_{0.15}\,\downarrow$} &
  \colhead{$\sigma_{\rm NMAD}\,\downarrow$} & \colhead{$\eta_{0.15}\,\downarrow$} &
  \colhead{$\sigma_{\rm NMAD}\,\downarrow$} & \colhead{$\eta_{0.15}\,\downarrow$} &
  \colhead{$\sigma_{\rm NMAD}\,\downarrow$} & \colhead{$\eta_{0.15}\,\downarrow$}
}
\startdata
\cutinhead{All $z$}
$N$             & \multicolumn{2}{c}{1029} & \multicolumn{2}{c}{1029} & \multicolumn{2}{c}{422} & \multicolumn{2}{c}{1253} \\
LePhare         & 0.0373 & 0.0933 & 0.0381 & 0.0777 & 0.0360 & 0.1114 & 0.0305 & 0.0431 \\
GPz             & 0.0443 & 0.0437 & 0.0655 & 0.0884 & 0.0470 & 0.0521 & 0.0834 & 0.1764 \\
FlexZBoost      & 0.0263 & 0.0398 & 0.0311 & 0.0476 & 0.0249 & 0.0521 & 0.0217 & 0.0287 \\
Mantis Shrimp   & 0.0798 & 0.2148 & 0.0798 & 0.2148 & 0.0790 & 0.2322 & 0.0774 & 0.1708 \\
DeepDISC-photoz & 0.0338 & 0.1079 & 0.0406 & 0.0952 & 0.0359 & 0.1374 & 0.0432 & 0.0990 \\
Hard            & 0.0237 & 0.0272 & 0.0300 & 0.0350 & 0.0231 & 0.0427 & 0.0225 & 0.0168 \\
Soft            & 0.0214 & 0.0243 & 0.0276 & 0.0340 & $\mathbf{0.0198}$ & 0.0379 & $\mathbf{0.0213}$ & 0.0152 \\
TabPFN          & $\mathbf{0.0206}$ & $\mathbf{0.0224}$ & $\mathbf{0.0269}$ & $\mathbf{0.0321}$ & 0.0206 & $\mathbf{0.0308}$ & 0.0223 & $\mathbf{0.0128}$ \\
\cutinhead{$z^{\rm spec} < 0.5$}
$N$             & \multicolumn{2}{c}{486} & \multicolumn{2}{c}{486} & \multicolumn{2}{c}{202} & \multicolumn{2}{c}{613} \\
LePhare         & 0.0499 & 0.1132 & 0.0485 & 0.0761 & 0.0472 & 0.1337 & 0.0387 & 0.0587 \\
GPz             & 0.0562 & 0.0679 & 0.0824 & 0.1317 & 0.0596 & 0.0891 & 0.1033 & 0.3409 \\
FlexZBoost      & 0.0318 & 0.0473 & 0.0369 & 0.0658 & 0.0322 & 0.0644 & 0.0260 & 0.0392 \\
Mantis Shrimp   & 0.0766 & 0.2058 & 0.0766 & 0.2058 & 0.0737 & 0.2376 & 0.0492 & 0.1060 \\
DeepDISC-photoz & 0.0470 & 0.1296 & 0.0550 & 0.1255 & 0.0494 & 0.1634 & 0.0686 & 0.1436 \\
Hard            & 0.0302 & 0.0391 & 0.0343 & 0.0535 & 0.0336 & 0.0693 & 0.0278 & 0.0212 \\
Soft            & $\mathbf{0.0290}$ & 0.0350 & $\mathbf{0.0337}$ & 0.0535 & 0.0322 & 0.0644 & $\mathbf{0.0239}$ & 0.0196 \\
TabPFN          & 0.0304 & $\mathbf{0.0309}$ & 0.0343 & $\mathbf{0.0412}$ & $\mathbf{0.0306}$ & $\mathbf{0.0495}$ & 0.0245 & $\mathbf{0.0147}$ \\
\enddata
\tablecomments{All models, including the reliability regressors and the TabPFN context, are those fit on DP1 ECDF-S (Section~\ref{sec:results-dp2}). Mantis Shrimp does not use Rubin data, so its entries in the two ECDF-S columns are identical. The ECDF-S, DP1 column differs slightly from Table~\ref{tab:main} because it is restricted to objects with all five predictions in both releases. Hard and Soft are the reliability-weighted ensembles of Table~\ref{tab:main}; TabPFN is direct meta-regression with TabPFN, represented by the median of its predictive distribution.}
\end{deluxetable*}

\subsection{Transfer to Rubin Data Preview 2}
\label{sec:results-dp2}

The models of the preceding sections are trained and evaluated on DP1 data in one field. 
To test whether the results transfer, we apply them without refitting to Rubin Data Preview 2 (DP2), which is built from LSSTCam data \citep{RubinDP2}, whereas DP1 is built from LSSTComCam data. 
The base estimators, the fill values for missing photometry, the imputation statistics, and the reliability regressors are those fit on DP1, and TabPFN uses the DP1 ensemble-training subset as context, i.e. no DP2 object is used to fit or tune any model. 
We evaluate the base estimators, the hard and soft ensembles and TabPFN on two samples. 
The first contains the DP1 evaluation objects in ECDF-S, measured in DP2. 
Its galaxies and reference redshifts are those of DP1, so differences from DP1 isolate the change of camera, observations and processing. 
The second is drawn from the COSMOS field and differs from the DP1 sample in its galaxies and in its reference redshifts. 
Intervals in this section are 95\% percentile intervals of 2000 paired bootstrap resamples of the objects in each sample.

For ECDF-S, the 1048 DP1 evaluation objects are matched to DP2 objects within 1\arcsec, with every object having exactly one match. 
Magnitudes are computed from the DP2 cModel fluxes as for DP1 (Section~\ref{sec:data}), with the DP1 $E(B-V)$ values. 
DeepDISC-photoz is applied to cutouts of the DP2 coadded images, preprocessed as for DP1, where 1035 of the 1048 objects have a corresponding cutout. 
Mantis Shrimp does not use Rubin data, so its predictions are unchanged. 
The comparison uses the 1029 objects with all five predictions in both releases, 486 of them at $z^{\rm spec} < 0.5$. 
On these objects, the median DP2$-$DP1 magnitude difference is between $-0.008$ and $+0.022$ in $griz$, and $+0.057$ and $+0.039$ in $u$ and $y$. 
The NMAD of the per-object differences is 0.035 to 0.064 in $griz$, and 0.35 and 0.20 in $u$ and $y$.

For COSMOS, reference redshifts are taken from the compilation distributed through the Photo-z Server \citep{PZServer}. 
We select spectroscopic and prism or grism redshifts with a homogenized quality flag of at least 3 and $0 < z \le 0.8$ and match them to DP2 objects within 1\arcsec. 
From the matches we draw 1298 objects at random, without replacement, in cells of 0.5\,mag in $i$ and 0.1 in $z^{\rm spec}$, taking from each cell 1.2 times the number of DP1 evaluation objects in it, rounded up, so that the joint distribution of $i$ and $z^{\rm spec}$ follows that of the DP1 evaluation subset (medians of $i$ and $z^{\rm spec}$: 21.38 and 0.511 for the 1298 COSMOS objects, similar to 21.36 and 0.524 for the 1048 DP1 evaluation objects). 
Photometry and extinction corrections are computed as for DP1, and DeepDISC-photoz and Mantis Shrimp are run as for ECDF-S. 

All five estimators return a prediction for 1278 objects.
Subsequently, the cut $g < 25$ (cModel) of the DP1 sample removes 25 of them, leaving 1253, of which 613 are at $z^{\rm spec} < 0.5$. Of these 1253 redshifts, 893 come from the COSMOS Spectroscopic Redshift Compilation \citep{Khostovan2026COSMOS}, 200 from DESI DR1 \citep{DESI2025DR1}, 94 from zCOSMOS \citep{Lilly2007zCOSMOS}, and 66 from seven other programs, among them PRIMUS (38). 
The two fields differ in the type of reference redshift: 1214 of the 1253 COSMOS redshifts are spectroscopic, against 422 of the 1042 DP1 evaluation objects, most of the others being PRIMUS prism redshifts. 
We therefore also report the DP1 evaluation objects with spectroscopic redshifts (422 objects, 202 at $z^{\rm spec} < 0.5$). 

Table~\ref{tab:dp2} lists the results. 
On the ECDF-S objects, the scatter of each base estimator that uses Rubin data is higher in DP2 than in DP1. 
GPz is affected most, with scatter increasing from 0.0443 to 0.0655 and outlier rate from 0.0437 to 0.0884, and LePhare changes least, with scatter increasing from 0.0373 to 0.0381 and outlier rate decreasing from 0.0933 to 0.0777. 
The scatter of DeepDISC-photoz and FlexZBoost increase respectively from 0.0338 to 0.0406 and from 0.0263 to 0.0311 (difference $+0.0048$, 95\% interval $+0.0018$ to $+0.0081$). 
The scatter of the second-stage methods increases by similar amounts: 
$+0.0062$ for the soft ensemble ($+0.0035$ to $+0.0090$), 
$+0.0063$ for the hard ensemble ($+0.0033$ to $+0.0091$),
and $+0.0064$ for TabPFN ($+0.0037$ to $+0.0085$). 
Their outlier rates increase minimally by 0.008 to 0.010, where the soft ensemble and TabPFN have the same increase of $+0.0097$;
note that its 95\% interval excludes zero for TabPFN ($+0.0010$ to $+0.0194$) and has a lower end of zero for the soft ensemble ($+0.0000$ to $+0.0194$).

The second stage keeps its advantage over FlexZBoost on DP2. 
The soft ensemble has lower scatter and outlier rate than FlexZBoost (differences $-0.0035$, 95\% interval $-0.0060$ to $-0.0008$, and $-0.0136$, $-0.0233$ to $-0.0029$), against $-0.0049$ and $-0.0155$ on DP1 for the same objects, and for TabPFN, the differences are $-0.0042$ ($-0.0072$ to $-0.0014$) and $-0.0155$ ($-0.0272$ to $-0.0039$). 
The hard ensemble keeps a lower outlier rate ($-0.0126$; $-0.0224$ to $-0.0029$) but not a lower scatter ($-0.0011$; $-0.0035$ to $+0.0012$). 
At $z^{\rm spec} < 0.5$, as on DP1, the differences between the soft ensemble and FlexZBoost are not significant ($-0.0032$, $-0.0083$ to $+0.0017$; $-0.0123$, $-0.0309$ to $+0.0062$), however for TabPFN, the reduction in outlier rate is significant ($-0.0247$; $-0.0453$ to $-0.0062$).

In COSMOS, the second stage does not further reduce the scatter beyond FlexZBoost's $\sigma_{\rm NMAD} = 0.0217$ and $\eta_{0.15} = 0.0287$, lower than in either ECDF-S sample; 
the soft ensemble, the hard ensemble and TabPFN reach 0.0213, 0.0225 and 0.0223, and none differs significantly from FlexZBoost (soft ensemble: $-0.0004$, $-0.0024$ to $+0.0012$). 
All three reduce the outlier rate, to 0.0152, 0.0168 and 0.0128 (soft ensemble: $-0.0136$, $-0.0208$ to $-0.0072$; TabPFN: $-0.0160$, $-0.0239$ to $-0.0088$). 
At $z^{\rm spec} < 0.5$ the reductions are larger, from 0.0392 for FlexZBoost to 0.0196 for the soft ensemble ($-0.0196$; $-0.0326$ to $-0.0082$) and 0.0147 for TabPFN ($-0.0245$; $-0.0392$ to $-0.0130$). 
Of the samples in this paper, COSMOS is the only one in which the soft ensemble significantly reduces the low-redshift outlier rate. 
On the DP1 objects with spectroscopic redshifts, the soft ensemble has lower scatter than FlexZBoost ($-0.0051$; $-0.0085$ to $-0.0012$), showing that the absence of a gain in scatter is not explained by the type of reference redshift alone.

As one might expect based on \citet{2022PASP..134d4501S}, GPz fails in COSMOS, with $\sigma_{\rm NMAD} = 0.0834$ and $\eta_{0.15} = 0.1764$, and $\eta_{0.15} = 0.3409$ with a mean offset of $+0.116$ at $z^{\rm spec} < 0.5$. 
The reliability regressors, fit on DP1, diagnose these failures;
the mean soft weight of GPz is 0.022 on its 221 outliers and 0.109 on its other objects, a ratio of about 5, comparable to the ratios of 1.7 to 5.2 found on DP1 at $z^{\rm spec} \ge 0.2$ (Section~\ref{subsec:why}). 
The soft ensemble therefore down-weights an estimator that fails in a field on which the regressors were not trained.

TabPFN and the soft ensemble do not differ significantly in scatter or outlier rate in any of the four samples, globally or at $z^{\rm spec} < 0.5$. 
TabPFN uses the photometry directly, and on DP1 it reaches the same accuracy from the photometry alone (Section~\ref{sec:results-tabpfn}), though its scatter nevertheless increases from DP1 to DP2 by the same amount as that of the soft ensemble whereas it keeps a lower low-redshift bias on the ECDF-S objects. 
At $z^{\rm spec} < 0.5$ its mean offset increases from 0.0081 in DP1 to 0.0135 in DP2, against 0.0156 to 0.0267 for the soft ensemble and 0.0198 to 0.0266 for FlexZBoost. 
On DP2 its $|\langle \Delta z_{\rm norm} \rangle|$ is lower than that of the soft ensemble by 0.0132 (95\% interval $-0.0163$ to $-0.0099$), and the soft ensemble no longer reduces the offset of FlexZBoost ($+0.0001$, $-0.0043$ to $+0.0044$). 
In COSMOS the offsets at $z^{\rm spec} < 0.5$ are 0.0113 for FlexZBoost, 0.0027 for the soft ensemble and $-0.0015$ for TabPFN. 
The soft ensemble and TabPFN both reduce the offset of FlexZBoost ($-0.0087$, $-0.0139$ to $-0.0034$; $-0.0098$, $-0.0172$ to $-0.0010$) and do not differ significantly from each other ($-0.0012$, $-0.0053$ to $+0.0045$).

The reduction in outlier rate by the soft ensemble and TabPFN therefore transfers to both DP2 samples without refitting. 
The reduction in scatter transfers to the ECDF-S objects, at about 70\% of its DP1 value for the soft ensemble, but not to COSMOS, where FlexZBoost alone has lower scatter than in ECDF-S.

\section{Discussion}
\label{sec:discussion}

In this section, we explore the underlying drivers for our results (Section~\ref{subsec:why}), the limitations of this work (Section~\ref{sec:lim}), and future directions (Section~\ref{sec:future}).

\subsection{Why the ensemble helps}
\label{subsec:why}

The ensemble improves on the base models because their failures are differently located, as Figure~\ref{fig:base} shows, and because the second-stage regressor can identify from the auxiliary features which models are unreliable for a given object. 
Neither condition is guaranteed; 
Section~\ref{subsec:limit-ens} discusses what happens when either fails. 
The remainder of this section addresses why the specific way the predicted errors are used matters as much as their accuracy.

When the base models agree, the ensemble averages over small independent errors. 
When they disagree, the predicted-error estimates allow it to select or upweight the more reliable model for that object. 
This object-level adaptivity matters most in the regimes where degeneracies are localized and model-dependent, which is the primary motivation for this work.

The two ways of using the predicted errors are not equally robust. 
The hard ensemble depends only on which model has the smallest predicted error, so it is sensitive to the \emph{ranking} of the $\hat{E}_{ij}$ and discards their magnitudes; 
weighted averaging depends on the magnitudes and is insensitive to small changes in rank. 
This matters because the reliability regressor identifies gross failures but does not order comparable estimators reliably. 
At $z^{\rm spec} \ge 0.2$, the mean soft weight of each estimator is 1.7 to 5.2 times lower on its own catastrophic outliers than on its other objects. 
Over the full sample, however, the estimator with the lowest predicted error is the most accurate one for only 30\% of objects, against 26\% for always choosing FlexZBoost and 20\% for a random choice.

When the ranking is wrong, the hard ensemble commits fully to the wrong model, whereas a weighted average shifts by an amount set by how different the predicted errors are---which, in precisely those ambiguous cases, is small. 
Averaging also suppresses the independent component of the base-model errors when several models are near-equally reliable, an effect selection cannot access at all.

Both effects are visible in the results. 
The soft ensemble has lower scatter than the hard ensemble globally (Section~\ref{sec:results-ens}) and under each of the four error targets (Table~\ref{tab:target}). 
At $z^{\rm spec} < 0.5$ the hard rule is also more sensitive to the choice of target: 
its scatter spans 0.0302 to 0.0342 across the four targets, against 0.0288 to 0.0306 for the soft rule. 
The selective ensemble, which leaves FlexZBoost only when the predicted improvement exceeds a threshold, does not fall between the two. Its global scatter, 0.0248, is higher than both, and its difference from FlexZBoost ($-0.0010$, 95\% interval $-0.0035$ to $+0.0007$) is not significant.

The PDF-derived features provide an additional source of information, though their contribution is small (Table~\ref{tab:ablation}, Appendix~\ref{app:ablation}). 
Base models that produce broad, multimodal, or edge-concentrated PDFs signal low confidence in their own predictions that the ensemble can use as PDF-derived features. 
Removing the PDF-derived features raises the soft-ensemble scatter from 0.0213 to 0.0224, a difference not significant at 95\% ($+0.0011$, $-0.0002$ to $+0.0027$). 
However, removing the inter-model disagreement statistics has a larger effect, raising the scatter to 0.0234 ($+0.0021$, $+0.0006$ to $+0.0039$) and the outlier rate from 0.0240 to 0.0345 ($+0.0106$, $+0.0038$ to $+0.0182$). 
With photometric features alone, the soft ensemble reaches 0.0283 and 0.0432, worse than FlexZBoost.

\subsection{Limitations}
\label{sec:lim}

Here we discuss the limitations of validity of the base model (Section~\ref{subsec:limit-base}) and other combination strategies (Section~\ref{subsec:limit-ens}).

\subsubsection{Base model limitations}
\label{subsec:limit-base}

The ensemble can only combine information that the base models provide, so the limitations of individual estimators propagate into the ensemble layer. 
Additionally, the redshift cut is applied to the reference redshift; 
a photometrically selected application sample will contain objects above $z = 0.8$, outside the training range of the base estimators and the ensemble.
The base estimators are run with default or near-default settings and were not tuned to this sample (Section~\ref{subsec:base}).
As tuning them could narrow the gap between the best single estimator and the combinations, the rest of this section outlines the specifics for each of the individual estimators.

\textsc{LePhare}'s performance depends on the realism and completeness of its template library and on the quality of photometric calibration. 
Certain color--redshift combinations, particularly for objects with strong emission lines or starburst-like spectra, may be poorly represented by a restricted template set, leading to persistent degeneracies in the redshift solution \citep{Ilbert2009}. 
\textsc{FlexZBoost} and \textsc{GPz} are limited by the representativeness of their spectroscopic training sets and may underperform in regions of color--magnitude space that are sparsely covered by the training sample.

For the image-based models, \textsc{Mantis Shrimp} was used as a fixed pretrained model without retraining on the target data. 
This introduces potential domain-shift effects, particularly at higher redshifts where the mismatch between its training domain and our sample may be largest. 
Since the primary objective of this work is to mitigate low-redshift degeneracies at $z \lesssim 0.5$, we do not require the pretrained model to be optimal over the full redshift range, but this design choice limits the generalizability of our results. 
Its PDFs extend to $z = 1.6$; truncating them to $[0, 0.8]$ removes more than half of the probability mass for 269 of the 1042 evaluation objects (Section~\ref{sec:metrics}), and its point estimate is the mean of the full distribution rather than a mode on $[0, 0.8]$, so its PDF metrics and its contribution to the pooled PDFs are not directly comparable with those of the other estimators. 
\textsc{DeepDISC-photoz} was retrained on our data but remains subject to the usual limitations of image-based models, including sensitivity to image resolution, blending, and the size of the training set.

Additionally, DeepDISC-photoz returns no prediction for the small number of objects that produced no image cutout during preprocessing. 
Rather than operate with reduced information for those objects, we exclude them from the common sample (Section~\ref{sec:data}); 
they amount to 0.6\% of the evaluation subset and are consistent in sky position, redshift, and magnitude with the objects retained. 

\subsubsection{Limitations of the combination strategies}
\label{subsec:limit-ens}

The ensemble's ability to improve over the base models depends on two  conditions: 
the base models must have complementary failure modes, 
and the second-stage regressor must be able to predict which model is reliable for a given object. 
When these conditions are met, the ensemble can selectively trust the right model in the right regime. 
When they are not, the gains are limited. 
If all base models fail in the same way on a given object, for example, in redshift regimes where the available filter set provides insufficient color leverage for any method, the ensemble has no better option to select and cannot improve on the individual predictions. 
A weighted combination redistributes weight among the existing estimates and cannot recover information that none of them carries. 
An estimator that brings information from outside the Rubin data can nevertheless improve a second-stage model even when it is the weakest on its own; 
given the photometry and \textsc{Mantis Shrimp} alone, TabPFN reaches the low-redshift bias of the five-estimator configuration (Appendix~\ref{app:ablation}). 
This information depends on Pan-STARRS coverage, which does not extend over much of the Rubin footprint (Section~\ref{subsubsec:shrimp}).

The quality of the ensemble also depends on the accuracy of the second-stage error predictions. 
If the reliability regressor misidentifies which model is most accurate for a given object, the ensemble can perform worse than simply adopting the globally best base model. 
This risk is highest in regions of feature space that are poorly represented in the ensemble training set, where the second-stage model must extrapolate.

The comparison with the base estimators is also not at equal label budget. 
The second-stage models are fit on the 1132 objects of the ensemble-training subset, which the base estimators do not see, while \textsc{FlexZBoost} is trained on the 4993 objects of the base-training subset. 
Refitting the base estimators on all 6129 labeled objects outside the evaluation subset, with out-of-fold base predictions for the second stage, would test whether the second stage still improves on them when they are trained on every label. 

The bootstrap intervals resample the evaluation objects only and do not include the variance from the choice of split or from refitting. 
For the normalizing flow, Appendix~\ref{app:optimizer} reports measurements of this variance.
Over five splits, the standard deviations of its $\sigma_{\rm NMAD}$ and $\eta_{0.15}$ are 0.0006 and 0.0030 with the posterior mean as point estimate, comparable to several of the differences between methods reported here.

The conditional normalizing flow reaches $\sigma_{\rm NMAD} = 0.0272$ and $\eta_{0.15} = 0.0307$, higher than the reliability-weighted ensembles on both, but its posterior and the predictive distribution of TabPFN are the only distributions in Table~\ref{tab:pit} whose PIT values are consistent with uniform (Section~\ref{sec:results-pdf}). 
Its higher scatter may reflect the size of the training sample rather than the functional form;
it is fit on roughly 900 objects after its internal validation split, an order of magnitude fewer than a conditional density model over 41 features would ordinarily require. 
A substantially larger spectroscopic sample, or a conditional density model that takes the base-model posteriors directly as inputs, would test this (Section~\ref{sec:future}).

Finally, the second-stage models use the base-model PDFs only through summary diagnostics (e.g., characteristic width, tail mass, and boundary mass).
The soft-weighted pool of Section~\ref{sec:results-pdf} combines the full base-model PDFs with the soft-ensemble weights and has, with TabPFN, the lowest CRPS of the distributions we evaluate, but it is over-dispersed, and its weights are fit to point-estimate errors rather than to a PDF-level score. 
The flow conditions on the summary diagnostics because the \texttt{pzflow} implementation used here does not take full input PDFs \citep{Crenshaw2024pzflow}.

\subsection{Future directions}
\label{sec:future}

The most direct extension is a calibrated PDF-level combination for per-object decisions. 
The soft-weighted pool already combines the full base-model PDFs but is over-dispersed (Section~\ref{sec:results-pdf}). 
Fitting the weights to a PDF-level score such as the CRPS, recalibrating the pool with a beta-transformed linear pool \citep{RanjanGneiting2010, GneitingRanjan2013}, or recalibrating it locally in feature space \citep{Dey2021, Dey2022LADaR} would address this while preserving multimodality and asymmetry in the combined PDF.

A second direction is to expand the set of base estimators. 
The ensemble gains are fundamentally limited by the diversity of the models it combines. 
Adding estimators with different inputs and assumptions---such as self-organizing-map-based methods, nearest-neighbor approaches, or models trained on different photometric feature sets---would increase the likelihood of complementary failure modes and expand the regimes where the ensemble can improve over individual models.

\textsc{Mantis Shrimp} was used here without retraining (Section~\ref{subsec:limit-base}). Its training code is public,\footnote{\url{https://github.com/pnnl/MantisShrimp}} and retraining it on in-domain labels, or adapting it to Rubin imaging, may increase its contribution, which in this work came mainly through the low-redshift bias of TabPFN (Appendix~\ref{app:ablation}).

The ensemble framework could also be extended to incorporate selection-aware training. 
The spectroscopic training sample used in this work is not representative of the full photometric population, and the ensemble inherits any biases introduced by this mismatch. 
Reweighting the ensemble training set to better match the target photometric distribution, or training the second-stage models with explicit corrections for spectroscopic incompleteness, could improve performance on underrepresented populations.

Finally, the test of Section~\ref{sec:results-dp2} applies models trained in one DP1 field to DP2 data without refitting. 
Retraining the base estimators and the second stage on spectroscopic samples from several DP2 fields, and evaluating on fields held out from both stages, would test whether the transfer holds for models trained on a more diverse population, and whether the scatter reduction found in ECDF-S also appears where the best single estimator is more accurate, as in COSMOS. 
A larger training footprint, such as that of the full LSST survey, would also give the second-stage regressor more objects in the regions of color--magnitude space that are sparsely sampled here.

\section{Conclusion} 
\label{sec:conclusion}

In this work, we address the matter of reconciling disparate photo-$z$ estimates for the purpose of decision-making, e.g. sample selection. 
We have constructed an object-level ensemble of five heterogeneous photometric redshift estimators---the template-fitting code \textsc{LePhare}, the empirical estimators \textsc{FlexZBoost} and \textsc{GPz}, and the image-based estimators \textsc{DeepDISC-photoz} and \textsc{Mantis Shrimp}---and evaluated it on 1042 galaxies with $z^{\rm spec} \le 0.8$ in the Rubin DP1 ECDF-S field. 
A second-stage model predicts, for each object and each base estimator, how large that estimator's error is likely to be, and maps those predictions into combination weights.

The reliability-weighted ensembles improve globally on every base estimator. 
The soft ensemble reaches $\sigma_{\rm NMAD} = 0.0213$ and $\eta_{0.15} = 0.0240$, against 0.0258 and 0.0403 for FlexZBoost, the strongest individual model, corresponding to reductions of 17\% and 40\%. 

The improvement is not uniform across redshift. 
In the low-redshift regime $z^{\rm spec} < 0.5$ that motivates this work, the corresponding values are 0.0288 and 0.0346 against 0.0314 and 0.0488; 
these reductions, 8\% and 29\%, are not significant at 95\% with this sample. 
The outlier rate improves most over $0.2 < z^{\rm spec} < 0.6$, while in the outlier peak at $0.1 < z^{\rm spec} < 0.2$ the ensembles do no better than FlexZBoost; 
half of the failures there are shared by all five estimators, and for the rest the reliability layer does not identify the failing estimator. 
At the PDF level, pooling the base-model PDFs with the soft-ensemble weights gives a CRPS of 0.0299 against 0.0357 for FlexZBoost, but the pooled PDFs are over-dispersed. 

Weighted averaging outperforms selection; 
the soft ensemble has lower scatter than the hard ensemble globally and under each of four error targets, and the hard rule is more sensitive to the choice of target at $z^{\rm spec} < 0.5$, since it depends on the ranking of the predicted errors rather than on their magnitudes. 
The reliability regressor effectively identifies gross failures but picks the most accurate estimator for only 30\% of objects. 
The gain does not come from removing per-estimator offsets, since the soft ensemble has lower scatter than the median of bias-corrected estimates by 0.0058. 
The choice of error target has little effect; 
the soft-ensemble $\sigma_{\rm NMAD}$ spans 0.0210 to 0.0228 across the four error definitions. 

Of the second-stage schemes that predict redshift directly instead of predicting reliability (residual stacking, direct meta-regression, support-vector regression, and a conditional normalizing flow), only direct meta-regression with the tabular foundation model TabPFN matches the reliability-weighted ensembles, with $\sigma_{\rm NMAD} = 0.0204$ and $\eta_{0.15} = 0.0221$; 
the others do not, and several do not improve on FlexZBoost at all. 
TabPFN reduces the low-redshift bias of the soft ensemble from 0.0152 to 0.0080, and its predictive distribution is calibrated and has a CRPS (0.0295) as low as that of the soft-weighted pool. 
Given photometry alone, it matches the soft ensemble in scatter and outlier rate; 
on these data the base-model outputs mainly reduce its low-redshift bias (cf.\ \citealt{Dey2026TFMphotoz}). 

Three caveats limit these results. 
First, the low-redshift bias is reduced but not removed; 
namely, FlexZBoost is biased by $+0.0191$ at $z^{\rm spec} < 0.5$, the reliability-weighted ensembles reduce this only to between 0.0133 and 0.0175, and TabPFN to 0.0080, partly through a negative offset at $0.3 < z^{\rm spec} < 0.5$. 
Most of this bias comes from $z^{\rm spec} < 0.2$, where all five base estimators are biased high, and weights based on the size of each estimator's errors cannot correct an offset that most of them share. 
Second, the models are also trained in a single field. 
Applied without refitting to DP2 data, the soft ensemble and TabPFN keep a significant reduction in outlier rate relative to FlexZBoost, for the same ECDF-S galaxies and in COSMOS, where it is also significant at $z^{\rm spec} < 0.5$; the reduction in scatter is retained in ECDF-S but not in COSMOS, where FlexZBoost alone already has lower scatter than in ECDF-S. 
With evaluation samples of about a thousand objects, several differences between the leading methods, particularly at $z^{\rm spec} < 0.5$, are not significant. 
Third, the reliability layer is trained on a region of color--magnitude space defined by the available spectroscopy, and every sample is selected on its reference redshift, $z^{\rm spec} \le 0.8$, so the metrics do not include objects at higher redshift that a photometric selection would admit.

The combinations are intended for applications that use a per-object redshift to make a decision, such as selecting targets for spectroscopic follow-up. 
Because each combined estimate mixes the implicit priors of the base estimators, neither the combined point estimates nor the combined distributions, including the calibrated TabPFN distributions, should be used for population-level inference, such as estimating tomographic redshift distributions, until those priors are well-characterized \citep{malz_how_2022, malz_how_2021}.
The methods developed here, however, can lead to substantial improvements in time-sensitive applications in which experimenters currently lack a principled route to reliability assessments of available photo-$z$ estimates.
Direct extensions planned for future work include combining the base-model posteriors directly instead of through summary diagnostics, to broaden the set of base estimators, and applying the framework over the wider LSST footprint, where the second-stage regressor would see a far more diverse population than the one available here.

\section*{Acknowledgements}
R. L., A. A., and G. N. gratefully acknowledge the support of the NSF-Simons AI-Institute for the Sky (SkAI) via grants NSF AST-2421845 and Simons Foundation MPS-AI-00010513. 
G. N. also gratefully acknowledges NSF support from NSF CAREER grant AST-2239364, supported in part by funding from Charles Simonyi, and DOE support through the Department of Physics at the University of Illinois, Urbana-Champaign (\#13771275).

B. D. is a postdoctoral fellow at the University of Toronto in the Eric and Wendy Schmidt AI in Science Postdoctoral Fellowship Program, a program of Schmidt Sciences.

J.S.S. acknowledges support from the NSERC through funding reference RGPIN-2023-04849.

This research used both the DeltaAI advanced computing and data resource, which is supported by the National Science Foundation (award OAC 2320345) and the State of Illinois, and the Delta advanced computing and data resource, which is supported by the National Science Foundation (award OAC 2005572) and the State of Illinois. 
Delta and DeltaAI are joint efforts of the University of Illinois Urbana-Champaign and its National Center for Supercomputing Applications.
    

\section*{Data availability}
The split indices, base-estimator predictions and second-stage code are available from the corresponding author on request.


\clearpage
\appendix

\section{Choice of error target}
\label{sec:abl-target}

\begin{figure*}
\includegraphics[width=\textwidth]{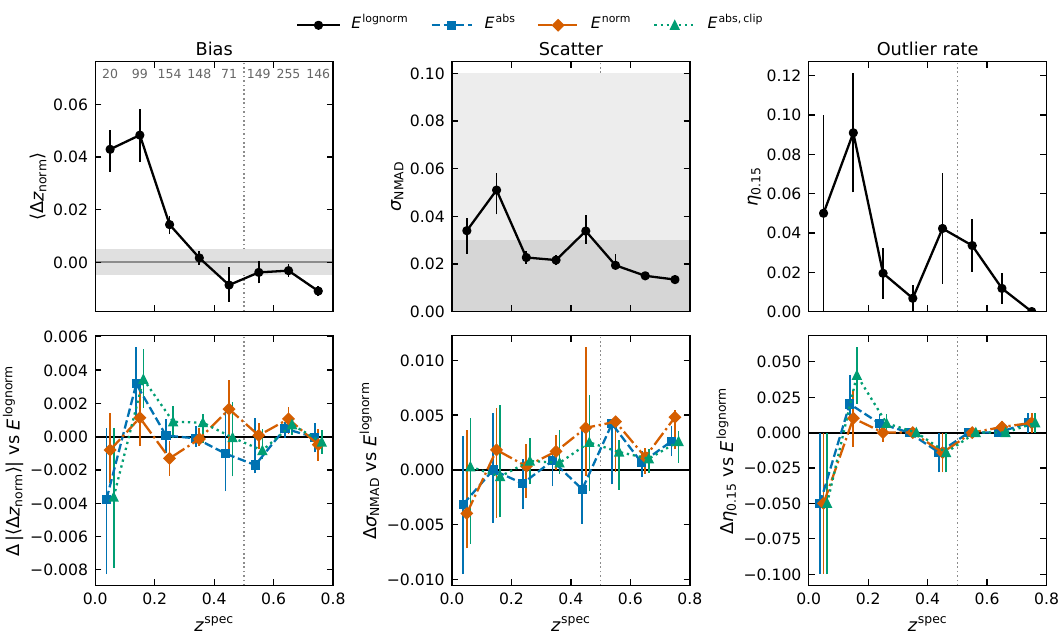}
\caption{As Figure~\ref{fig:binned}, for the soft ensemble under each of the four error-target definitions of Section~\ref{subsec:reliability}. 
Top: $E^{\rm lognorm}$. 
Bottom: each other target minus $E^{\rm lognorm}$. 
\label{fig:target}}
\end{figure*}

Section~\ref{subsec:reliability} defines four candidate error targets for the second-stage regressors (Equations~\ref{eq:err_abs}--\ref{eq:err_lognorm}). Table~\ref{tab:target} reports the hard and soft ensembles under each, and Figure~\ref{fig:target} shows the soft ensemble binned in spectroscopic redshift.
\startlongtable
\begin{deluxetable}{llcccc}
\tabletypesize{\footnotesize}
\tablecaption{Error-target ablation. Hard and soft reliability-weighted ensembles under each of the four error definitions of Section~\ref{subsec:reliability}. \label{tab:target}}
\tablehead{
  \colhead{Target} & \colhead{Rule} & \multicolumn{2}{c}{All $z$ ($N = 1042$)} & \multicolumn{2}{c}{$z^{\rm spec} < 0.5$ ($N = 492$)} \\
  \colhead{} & \colhead{} &
  \colhead{$\sigma_{\rm NMAD}\,\downarrow$} & \colhead{$\eta_{0.15}\,\downarrow$} &
  \colhead{$\sigma_{\rm NMAD}\,\downarrow$} & \colhead{$\eta_{0.15}\,\downarrow$}
}
\startdata
$E^{\rm abs}$        & hard & $0.0238^{+15}_{-15}$ & $0.0288^{+48}_{-48}$ & $0.0321^{+21}_{-27}$ & $0.0407^{+81}_{-81}$ \\
                     & soft & $0.0210^{+11}_{-7}$ & $0.0259^{+48}_{-48}$ & $0.0300^{+20}_{-28}$ & $0.0366^{+81}_{-81}$ \\
$E^{\rm norm}$       & hard & $0.0250^{+9}_{-12}$ & $0.0259^{+48}_{-48}$ & $0.0334^{+17}_{-30}$ & $0.0346^{+81}_{-81}$ \\
                     & soft & $0.0228^{+9}_{-13}$ & $0.0250^{+48}_{-48}$ & $0.0306^{+23}_{-17}$ & $0.0325^{+81}_{-81}$ \\
$E^{\rm abs,clip}$   & hard & $0.0258^{+10}_{-9}$ & $0.0278^{+48}_{-48}$ & $0.0342^{+19}_{-20}$ & $0.0386^{+81}_{-81}$ \\
                     & soft & $0.0222^{+10}_{-11}$ & $0.0278^{+48}_{-48}$ & $0.0303^{+19}_{-21}$ & $0.0407^{+102}_{-81}$ \\
$E^{\rm lognorm}$    & hard & $0.0237^{+11}_{-13}$ & $0.0269^{+48}_{-48}$ & $0.0302^{+27}_{-27}$ & $0.0386^{+102}_{-81}$ \\
                     & soft & $0.0213^{+11}_{-10}$ & $0.0240^{+48}_{-48}$ & $0.0288^{+21}_{-21}$ & $0.0346^{+81}_{-81}$ \\
\enddata
\tablecomments{$E_{\rm max} = 0.5$ in Equation~\ref{eq:err_abs_clip} and $\epsilon = 10^{-3}$ in Equation~\ref{eq:err_lognorm}. Superscripts and subscripts give the distance from the point value to the 84th and 16th percentiles of 2000 bootstrap resamples of the evaluation sample, in units of $10^{-4}$; the $z^{\rm spec} < 0.5$ columns are resampled separately. The resamples are those of Table~\ref{tab:main}. Hard and soft rules only; the soft mixture and selective ensemble carry additional free parameters and are not crossed with the target choice. Arrows indicate the direction of better performance.}
\end{deluxetable}

The soft rule has lower scatter than the hard rule under every target, both globally and at $z^{\rm spec} < 0.5$. Globally, the soft-ensemble $\sigma_{\rm NMAD}$ spans 0.0210 to 0.0228 across the four targets and the hard rule 0.0237 to 0.0258. At $z^{\rm spec} < 0.5$ the hard rule is more sensitive to the target, spanning 0.0302 to 0.0342 against 0.0288 to 0.0306 for the soft rule. This is consistent with the argument of Section~\ref{subsec:why} that averaging is more robust than selection to differences between predicted-error surfaces.

No target is best on every metric. $E^{\rm lognorm}$ (Equation~\ref{eq:err_lognorm}) gives the lowest global outlier rate (0.0240) and the lowest scatter at $z^{\rm spec} < 0.5$ (0.0288); $E^{\rm abs}$ gives a marginally lower global scatter (0.0210 against 0.0213), and $E^{\rm norm}$ a lower outlier rate at $z^{\rm spec} < 0.5$ (0.0325 against 0.0346). The differences between targets are at most 0.0018 in global scatter, comparable to the bootstrap intervals. We use $E^{\rm lognorm}$ throughout; the comparisons of Section~\ref{sec:results-ens} between the soft ensemble, the hard ensemble and FlexZBoost have the same sign under all four targets.

\clearpage

\section{Feature and estimator ablations}
\label{app:ablation}
Table~\ref{tab:ablation} reports the soft ensemble with groups of auxiliary features removed from the reliability regressors, and with one base estimator removed. Of the single feature groups, the inter-model disagreement statistics have the largest effect on the outlier rate (0.0345 without them, against 0.0240) and the PDF summaries the smallest. Removing both groups raises the outlier rate less than removing the disagreement statistics alone (0.0269 against 0.0345); a difference of this size may reflect variation between fits instead of an interaction between the two groups. Removing any single base estimator raises the global outlier rate, to between 0.0269 and 0.0336; removing FlexZBoost also gives the largest increase in scatter, to 0.0259.

\begin{figure*}
\includegraphics[width=\textwidth]{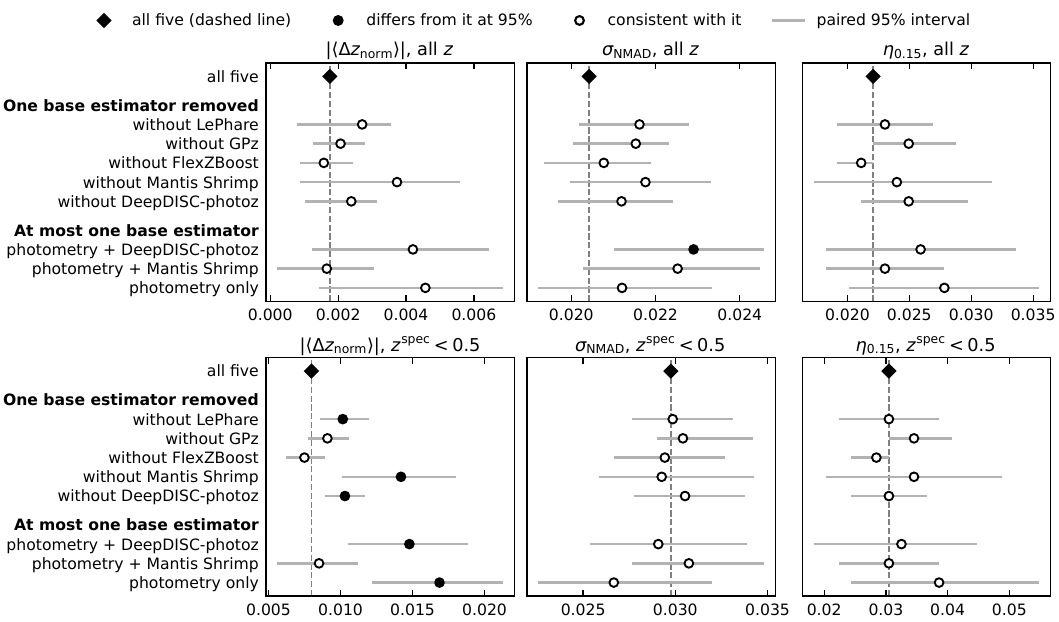}
\caption{TabPFN with subsets of the base estimators, on the evaluation sample. Top: all objects; bottom: $z^{\rm spec} < 0.5$. The diamond and dashed line mark TabPFN with all five base estimators. Upper group: one base estimator removed, with the auxiliary features rebuilt from the remaining four. Lower group: the photometric features with the point estimate and PDF summaries of one base estimator, or of none. In every configuration the ensemble-training subset is the context. Grey bars are the 95\% interval of the paired bootstrap difference from the five-estimator configuration, drawn about each value; filled markers denote intervals that exclude zero. The bias panels show $|\langle \Delta z_{\rm norm} \rangle|$. \label{fig:pfn_ablation}}
\end{figure*}

Figure~\ref{fig:pfn_ablation} shows the same test for TabPFN, with the features rebuilt as for Table~\ref{tab:ablation}. No single base estimator is needed for the scatter or outlier rate: with photometry alone, $\sigma_{\rm NMAD}$ and $\eta_{0.15}$ are consistent with those of the five-estimator configuration ($+0.0008$, 95\% interval $-0.0012$ to $+0.0029$; $+0.0058$, $-0.0019$ to $+0.0134$). The one configuration with significantly higher scatter than the five-estimator configuration is photometry with \textsc{DeepDISC-photoz} ($+0.0025$, 95\% interval $+0.0006$ to $+0.0042$); its difference from photometry alone is not significant ($+0.0017$, $-0.0001$ to $+0.0032$). The base estimators matter for the low-redshift bias, which rises from 0.0080 to 0.0169 with photometry alone ($+0.0089$, $+0.0042$ to $+0.0133$). Removing \textsc{Mantis Shrimp}, \textsc{DeepDISC-photoz} or \textsc{LePhare} raises it significantly, by 0.0062, 0.0023 and 0.0022; removing GPz or FlexZBoost does not. \textsc{Mantis Shrimp} alone recovers the full reduction: with photometry and \textsc{Mantis Shrimp} only, the low-redshift bias is 0.0085, consistent with the five-estimator value ($+0.0005$, $-0.0024$ to $+0.0033$) and lower than with photometry alone ($-0.0084$, $-0.0121$ to $-0.0041$). With photometry and \textsc{DeepDISC-photoz} only, it is 0.0148, not significantly lower than with photometry alone. \textsc{Mantis Shrimp} is the weakest base estimator and is itself biased by $+0.094$ at $z^{\rm spec} < 0.5$; as an input to a regressor, an estimate need not be unbiased to be informative.

\startlongtable
\begin{deluxetable}{lcccc}
\tabletypesize{\footnotesize}
\tablecolumns{5}
\tablecaption{Ablations of the soft ensemble. \label{tab:ablation}}
\tablehead{
  \colhead{} & \multicolumn{2}{c}{All $z$} & \multicolumn{2}{c}{$z^{\rm spec} < 0.5$} \\
  \colhead{Configuration} &
  \colhead{$\sigma_{\rm NMAD}\,\downarrow$} & \colhead{$\eta_{0.15}\,\downarrow$} &
  \colhead{$\sigma_{\rm NMAD}\,\downarrow$} & \colhead{$\eta_{0.15}\,\downarrow$}
}
\startdata
\cutinhead{Auxiliary features}
All features            & $0.0213^{+11}_{-10}$ & $0.0240^{+48}_{-48}$ & $0.0288^{+21}_{-21}$ & $0.0346^{+81}_{-81}$ \\
No PDF summaries        & $0.0224^{+12}_{-9}$ & $0.0250^{+48}_{-48}$ & $0.0304^{+17}_{-17}$ & $0.0366^{+81}_{-81}$ \\
No disagreement         & $0.0234^{+13}_{-10}$ & $0.0345^{+58}_{-58}$ & $0.0313^{+24}_{-18}$ & $0.0508^{+102}_{-85}$ \\
No PDF, no disagreement & $0.0242^{+12}_{-13}$ & $0.0269^{+48}_{-48}$ & $0.0337^{+25}_{-20}$ & $0.0366^{+81}_{-81}$ \\
Photometry only         & $0.0283^{+17}_{-17}$ & $0.0432^{+67}_{-58}$ & $0.0393^{+23}_{-22}$ & $0.0610^{+102}_{-102}$ \\
\cutinhead{Base estimators}
Without LePhare         & $0.0232^{+13}_{-9}$ & $0.0326^{+48}_{-48}$ & $0.0306^{+22}_{-15}$ & $0.0508^{+102}_{-102}$ \\
Without GPz             & $0.0218^{+9}_{-13}$ & $0.0307^{+48}_{-58}$ & $0.0284^{+17}_{-22}$ & $0.0427^{+102}_{-81}$ \\
Without FlexZBoost      & $0.0259^{+9}_{-14}$ & $0.0336^{+58}_{-58}$ & $0.0361^{+20}_{-18}$ & $0.0467^{+102}_{-102}$ \\
Without Mantis Shrimp   & $0.0222^{+10}_{-11}$ & $0.0298^{+48}_{-48}$ & $0.0299^{+18}_{-22}$ & $0.0447^{+102}_{-81}$ \\
Without DeepDISC-photoz & $0.0225^{+9}_{-7}$ & $0.0269^{+48}_{-48}$ & $0.0288^{+29}_{-16}$ & $0.0325^{+81}_{-81}$ \\
\enddata
\tablecomments{Top: auxiliary feature groups removed from all five reliability regressors. 
The rows remove $\mathbf{x}^{\rm pdf}$, $\mathbf{x}^{\rm dis}$, or both, and photometry only keeps $\mathbf{x}^{\rm phot}$ alone (Table~\ref{tab:features}).
Bottom: one base estimator removed, with the auxiliary features rebuilt from the remaining four. In every row the regressors are refit on the same training rows with the same settings. Superscripts and subscripts give the distance from the point value to the 84th and 16th percentiles of 2000 bootstrap resamples of the evaluation sample, in units of $10^{-4}$; the $z^{\rm spec} < 0.5$ columns are resampled separately. The resamples are those of Table~\ref{tab:main}. Arrows indicate the direction of better performance.}
\end{deluxetable}

\clearpage

\section{Base-model performance on the ensemble-training subset} \label{app:base_fit}

Table~\ref{tab:base_fit} reports the four metrics of Section~\ref{sec:metrics} for each base estimator on the ensemble-training subset, for all objects and for $z^{\rm spec} < 0.5$. 

\startlongtable
\begin{deluxetable*}{lcccccccc}
\tablecaption{Base-model performance on the ensemble-training subset, used to select the baseline estimator for the residual-stacking and selective ensembles. Left: all objects ($N = 1136$). Right: the low-redshift regime ($N = 553$). \label{tab:base_fit}}
\tablehead{
  \colhead{} & \multicolumn{4}{c}{All $z$} & \multicolumn{4}{c}{$z^{\rm spec} < 0.5$} \\
  \colhead{Method} &
  \colhead{$\langle \Delta z_{\rm norm} \rangle \to 0$} & \colhead{$\sigma_{\rm NMAD}\,\downarrow$} & \colhead{$\eta_{0.15}\,\downarrow$} & \colhead{$\sigma_{68}\,\downarrow$} &
  \colhead{$\langle \Delta z_{\rm norm} \rangle \to 0$} & \colhead{$\sigma_{\rm NMAD}\,\downarrow$} & \colhead{$\eta_{0.15}\,\downarrow$} & \colhead{$\sigma_{68}\,\downarrow$}
}
\startdata
LePhare         & $-0.0170$ & $0.0380$ & $0.0898$ & $0.0461$ & $0.0011$ & $0.0474$ & $0.0904$ & $0.0564$ \\
GPz             & $0.0008$ & $0.0460$ & $\mathbf{0.0511}$ & $0.0503$ & $0.0246$ & $0.0533$ & $\mathbf{0.0778}$ & $0.0584$ \\
FlexZBoost      & $0.0094$ & $\mathbf{0.0267}$ & $0.0599$ & $\mathbf{0.0305}$ & $0.0277$ & $\mathbf{0.0334}$ & $0.0832$ & $\mathbf{0.0371}$ \\
Mantis Shrimp   & $0.0821$ & $0.0716$ & $0.2042$ & $0.0934$ & $0.0947$ & $0.0623$ & $0.1591$ & $0.0702$ \\
DeepDISC-photoz & $0.0094$ & $0.0370$ & $0.1051$ & $0.0454$ & $0.0410$ & $0.0573$ & $0.1361$ & $0.0672$ \\
\enddata
\tablecomments{Metrics are as defined in Section~\ref{sec:metrics}. \textsc{DeepDISC-photoz} is evaluated on the 1132 objects (551 at $z^{\rm spec} < 0.5$) for which it returns a prediction. Boldface marks the best value in the $\sigma_{\rm NMAD}$, $\eta_{0.15}$ and $\sigma_{68}$ columns. This subset is used only to train the ensemble layer and to make design choices such as the baseline estimator; all performance figures reported in Section~\ref{sec:results} are computed on the held-out evaluation subset. Arrows indicate the direction of better performance; $\to 0$ denotes a signed quantity whose optimal value is zero.}
\end{deluxetable*}

\section{All second-stage schemes} \label{app:allmethods}

\begin{figure*}
\includegraphics[width=\textwidth]{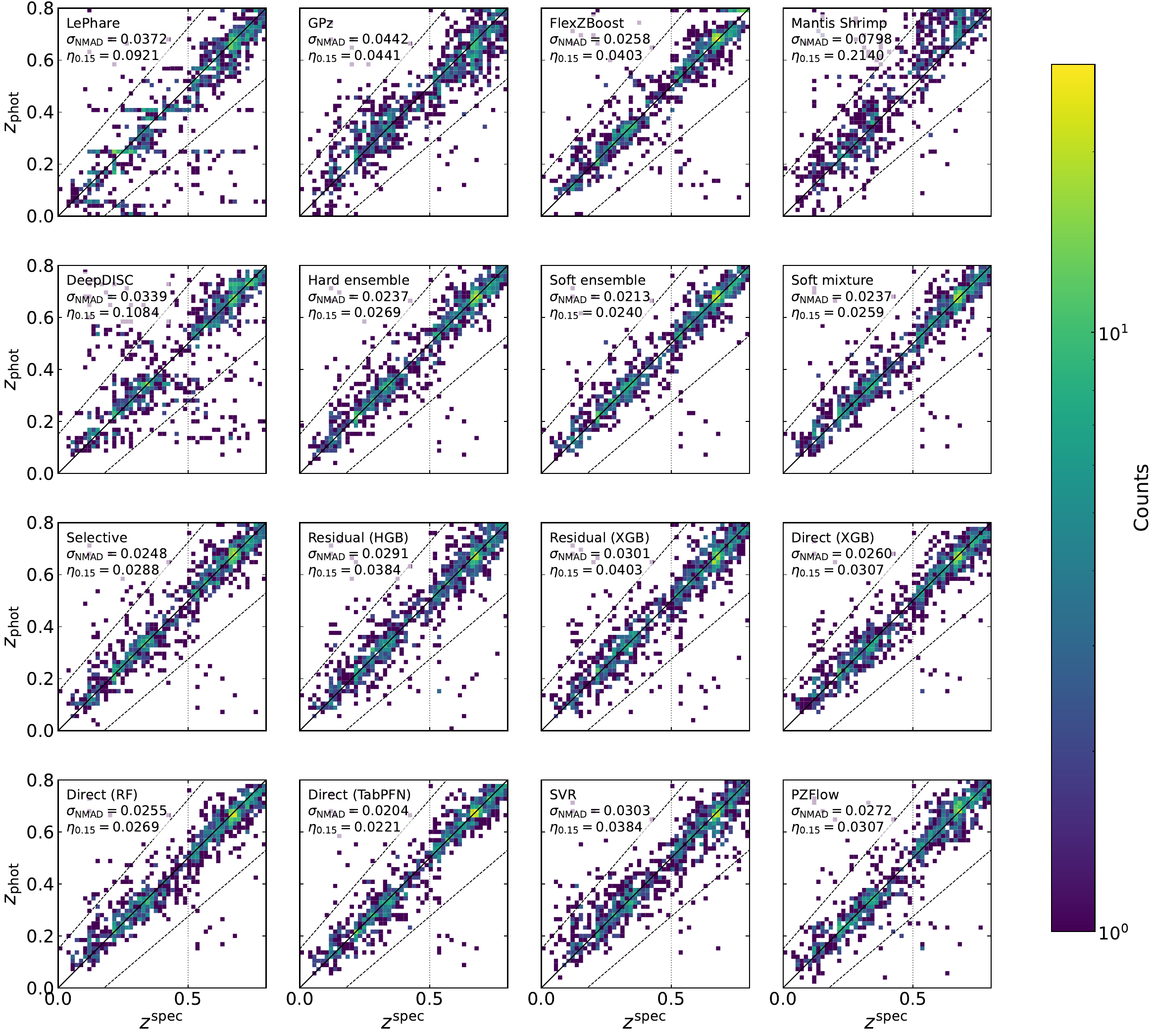}
\caption{As Figure~\ref{fig:base}, for all five base estimators and all eleven second-stage schemes, on the evaluation sample. The soft mixture uses $T = 0.08$, and the normalizing flow is represented by its posterior mode. \label{fig:sweep}}
\end{figure*}

Figure~\ref{fig:sweep} shows $z_{\rm phot}$ against $z^{\rm spec}$ for the five base estimators and the eleven second-stage schemes of Section~\ref{subsec:ens-methods} on the evaluation sample, with a common color scale. The values annotated in each panel are those of Table~\ref{tab:main}. The fixed-rule combinations are not shown.
 
\clearpage

\section{Optimizer selection for the conditional normalizing flow}\label{app:optimizer}

This appendix describes how the optimizer, learning rate, and batch size of the conditional normalizing flow (Section~\ref{subsec:flow}) were selected. All selection uses the ensemble-training subset only. Each configuration is scored by its validation negative log-likelihood (NLL): the training objective evaluated on the 20\% validation split (227 objects), taken at the epoch of lowest validation loss and averaged over the eight ensemble members. Because the validation split is small, each configuration is trained on three random train--validation splits, each with an independent initialization, and we report the mean and standard deviation of the validation NLL over the three.

We compare five optimizers. Adam \citep{Kingma2015} scales the step of each parameter by running averages of the first and second moments of its gradient. RAdam \citep{Liu2020} modifies Adam to reduce the variance of this scaling early in training. RMSProp \citep{Tieleman2012} scales each step by a running average of the squared gradient only. Lion \citep{Chen2023} updates each parameter by the sign of an interpolated momentum, so that every step has magnitude equal to the learning rate.  Stochastic gradient descent (SGD) applies the gradient with a single step size for all parameters. We use the \texttt{optax} implementations with their default settings, except for two changes that remove differences unrelated to the update rules being compared. The \texttt{optax} default for Lion includes decoupled weight decay \citep{Loshchilov2019} with coefficient $10^{-3}$, which no other optimizer applies; we set it to zero, so that none of the five is regularized by weight decay. The \texttt{optax} default for SGD has no momentum, whereas Adam and RAdam average the gradient over steps with coefficient 0.9; we give SGD momentum with the same coefficient, its standard form for neural-network training \citep{Sutskever2013}. RMSProp is used in its original form, without momentum.

\begin{figure*}
\centering
\includegraphics[width=\textwidth]{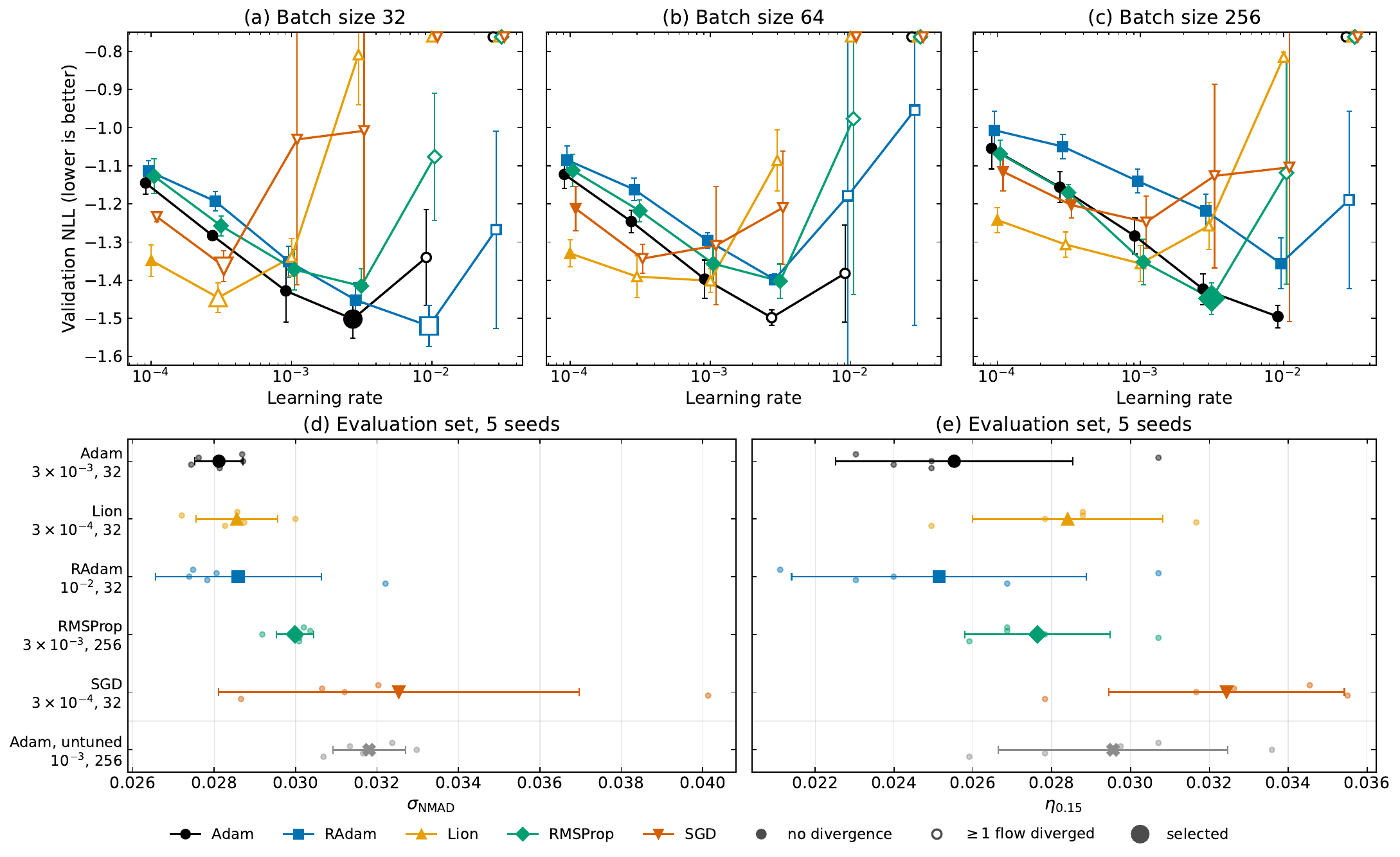}
\caption{Optimizer selection for the conditional normalizing flow. (a--c) Mean validation NLL over three train--validation splits against learning rate, for batch sizes 32, 64, and 256; error bars are the standard deviation over splits. Open markers denote configurations in which at least one of the 24 flows diverged; large markers denote the configuration selected for each optimizer. Configurations with mean validation NLL above $-0.75$ are drawn at the upper edge without connecting lines, and markers are offset horizontally for legibility. (d, e) $\sigma_{\rm NMAD}$ and $\eta_{0.15}$ on the evaluation subset for the selected configuration of each optimizer and for the configuration used before the selection (bottom row), labeled by learning rate and batch size. Small points are five independent splits; large markers and bars are their mean and standard deviation.}
\label{fig:optimizer_sweep}
\end{figure*}

All optimizers share one grid: six learning rates from $10^{-4}$ to $3\times10^{-2}$, spaced by factors of approximately three, and batch sizes of 32, 64, and 256. This gives 18 configurations per optimizer and 90 in total, each trained on the three splits. For each optimizer we select the configuration with the lowest mean validation NLL. The selected learning rate lies in the interior of the grid for all five optimizers (Figure~\ref{fig:optimizer_sweep}a--c). The selected batch size is the smallest tested for Adam, RAdam, Lion, and SGD, and the largest for RMSProp; the batch-size grid was not extended. For Adam at its selected learning rate, batch sizes 32 and 64 give the same validation NLL within the scatter ($-1.502\pm0.049$ and $-1.498\pm0.021$). 

A flow whose training loss becomes non-finite stops training and keeps the parameters of lowest validation loss reached before that point; we count such flows as diverged (open markers in Figure~\ref{fig:optimizer_sweep}a--c). Divergence limits the usable learning-rate range from above. At $3\times10^{-2}$, all optimizers except RAdam have a mean validation NLL above $-0.75$ at every batch size; these configurations are drawn at the upper edge of the panels. RAdam tolerates higher nominal learning rates because its variance rectification multiplies the Adam update by a factor that rises from $\approx0.03$ to $\approx0.5$ over the first $\sim$500 optimizer steps, comparable to the number of steps our runs at batch size 32 take to reach their lowest validation loss. Its effective step size is therefore smaller than its nominal learning rate.

At their selected configurations, RAdam ($10^{-2}$, batch size 32) and Adam ($3\times10^{-3}$, batch size 32) reach the lowest validation NLL, $-1.520\pm0.054$ and $-1.502\pm0.049$. Because the three splits are shared, the two can be compared split by split: RAdam is lower on all three, by 0.018 on average. RMSProp ($3\times10^{-3}$, batch size 256; $-1.448\pm0.041$) and Lion ($3\times10^{-4}$, batch size 32; $-1.446\pm0.038$) follow, and SGD ($3\times10^{-4}$, batch size 32; $-1.364\pm0.040$) ranks last. Of the 24 flows trained at the selected configuration, 8 diverged for RAdam, 4 for Lion, 1 for SGD, and none for Adam or RMSProp. We nevertheless adopt Adam instead of RAdam, for two reasons: Adam trains without divergence at its selected configuration, and RAdam differs from Adam only by its rectification factor, which over the length of our training runs acts as a warm-up \citep{MaYarats2021} and gives the two optimizers steps of similar size at their selected learning rates. 

To check that the selection carries over to point-estimate quality, the selected configuration of each optimizer and the pre-selection configuration were retrained on five further random splits with independent initializations and evaluated on the evaluation subset, with the posterior mean as the point estimate (Figure~\ref{fig:optimizer_sweep}d, e). These results were not used in the selection. Adam gives $\sigma_{\rm NMAD}=0.0281\pm0.0006$ and $\eta_{0.15}=0.0255\pm0.0030$. RAdam and Lion both give $\sigma_{\rm NMAD}=0.0286$, with standard deviations of 0.0020 and 0.0010, and their difference from Adam changes sign between splits. RMSProp gives a higher $\sigma_{\rm NMAD}$ than Adam on all five splits ($0.0300\pm0.0005$; $\eta_{0.15}=0.0276\pm0.0018$). The outlier rates of the four adaptive optimizers, 0.0251 to 0.0284, agree within their split-to-split scatter. SGD gives the highest values of both metrics, $\sigma_{\rm NMAD}=0.0325\pm0.0044$ and $\eta_{0.15}=0.0324\pm0.0030$, no better than the pre-selection Adam configuration, and the largest split-to-split scatter in $\sigma_{\rm NMAD}$, driven by one split at 0.040.

Relative to the pre-selection configuration ($\sigma_{\rm NMAD}=0.0318\pm0.0009$, $\eta_{0.15}=0.0296\pm0.0029$), the selected Adam configuration lowers $\sigma_{\rm NMAD}$ on every split, by 0.0037 on average (12\%). Most of the improvement therefore comes from the learning rate and batch size: among Adam, RAdam, and Lion, the mean $\sigma_{\rm NMAD}$ differs by 0.0005. The flow results in Section~\ref{sec:results} come from a single training run with the selected configuration and use the posterior mode, which gives $\sigma_{\rm NMAD}=0.0272$ and $\eta_{0.15}=0.0307$; with the posterior mean, the same run gives $\sigma_{\rm NMAD}=0.0272$ and $\eta_{0.15}=0.0269$, which compare directly with the five-split values above. The split-to-split standard deviations indicate the precision of such a single run.

\end{document}